\documentclass[sn-basic]{sn-jnl}% referee option is meant for double line spacing

\usepackage{graphicx}%
\usepackage{multirow}%
\usepackage{amsmath,amssymb,amsfonts}%
\usepackage{amsthm}%
\usepackage{array}
\usepackage{mathrsfs}%
\usepackage[title]{appendix}%
\usepackage{xcolor}%
\usepackage{textcomp}%
\usepackage{manyfoot}%
\usepackage{booktabs}%
\usepackage{algorithm}%
\usepackage{algorithmicx}%
\usepackage{algpseudocode}%
\usepackage{listings}%
\usepackage{tabularx}
\usepackage{booktabs}
\usepackage{multirow}
\usepackage{placeins}
\usepackage{bibunits}
\defaultbibliographystyle{sn-basic}
\defaultbibliography{sn-bibliography}

\theoremstyle{thmstyleone}%

\theoremstyle{thmstyletwo}%

\theoremstyle{thmstylethree}%

\begin{document}

\begin{bibunit}

\title[Article Title]{\centering
Prediction of Basin-Scale Flow Quantities in CCS from Pressure, Rate, and Surface Displacement Data}

\author*[1]{\fnm{Xiaowen} \sur{He}}\email{xiaowen@stanford.edu}

\author[1]{\fnm{Louis~J.} \sur{Durlofsky}}\email{lou@stanford.edu}

\affil*[1]{\orgdiv{Department of Energy Science and Engineering}, \orgname{Stanford University}, \\ \orgaddress{\city{Stanford}, \state{California}, \postcode{94305},  \country{USA}}}

\abstract{
%maximum of 250 words
To achieve gigatonne-scale carbon storage, multiple CO$_2$ storage projects must operate within the same aquifer. In such cases, injection at one site can drive brine across project boundaries, thus increasing pressure throughout the basin and limiting injection rates at neighboring sites. Managing storage under these conditions requires estimating large-scale flow quantities, such as brine flux between projects and project-average pressures, which cannot be measured directly. In this study we develop a data-space inversion (DSI) framework to predict these and other quantities, under high levels of geological uncertainty, from available observation data. The setup involves nine projects, each with a target injection rate of 2.0~Mt~CO$_2$/year, operating for 50~years. The workflow entails coupled flow and geomechanics simulations of 5000 prior geomodels, characterized by uncertain geological metaparameters and random geostatistical realizations. DSI requires the parameterization of time-series of quantities of interest. Parameterization is achieved using a Wasserstein autoencoder to jointly parameterize simulated responses and metaparameters, and a normalizing flow to map latent variables to Gaussian space. Posterior sampling is accomplished using a sequential Monte Carlo method. In two synthetic cases, conditioning on injection rates, bottom-hole pressures, and surface displacements from the first 10~years of operation is shown to enable accurate predictions of these quantities over the 50-year period. These observations tightly constrain project-average pressure and reduce uncertainty in brine flux and key metaparameters. The inclusion of in-situ pressure measurements further narrows the predicted brine-flux ranges. Finally, we demonstrate that early observations enable us to quantify pressure interference between projects.}


\maketitle

\section{Introduction}\label{sec:introduction}

Geological carbon storage (GCS) in deep saline aquifers represents a promising approach for reducing CO$_2$ emissions to the atmosphere. As the scale of carbon capture and storage (CCS) operations increases, multiple large-volume storage projects may operate within the same geological formation. Under these conditions, the impacts of injection can extend well beyond the boundaries of the CO$_2$ plumes. Pressure buildup can propagate over long distances, driving brine across project boundaries \citep{birkholzer2009basin,zhou2010modeling}. Such cross-boundary brine migration, referred to as brine trespass, can lead to operational, monitoring, permitting, and regulatory concerns \citep{birkholzer2009basin,bump2024pressure,ougiersimonin2026pressure}. The accurate modeling of storage operations at the basin scale is challenging, however, because the domains are extremely large and prior uncertainty is very high. The use of appropriate data assimilation (also referred to as history matching) procedures to reduce uncertainty in basin-scale flow behavior is thus essential for the optimal management of these systems. 

Our goal in this work is to introduce new data assimilation treatments to predict large-scale quantities of interest (QoIs) in a basin containing multiple CO$_2$ storage projects under geological uncertainty. 
We consider an idealized system with geological properties informed by previous models representing the Mt.~Simon formation in Illinois, USA~\citep{jiang2024,han2025accelerated}. The QoIs considered include injection rates and well bottom-hole pressures (BHPs), brine fluxes between neighboring projects, average pressure within each project, and first-order interproject pressure interference effects. Many of these quantities are large-scale integrated responses that are not directly observable. The available data considered in this study include injection rates, BHPs, interferometric synthetic aperture radar (InSAR) surface-displacement data, and pressure measurements from monitoring wells, over an initial 10-year period. Long-term predictions, out to 50~years, are then provided. We also infer key geological parameters jointly with these QoIs.

Basin-scale effects in GCS have been investigated in a number of simulation studies. Earlier regional-scale investigations showed that injection-induced pressure perturbations can extend well beyond the CO$_2$ plume and drive brine migration over large distances. \citet{birkholzer2009basin}, for example, considered 20 storage projects in the Illinois Basin and demonstrated that pressure buildup and brine migration from individual projects can interact at the basin scale. \citet{zhou2010modeling} further showed that pressure perturbations from multiple injection sites can interact rapidly even when the corresponding CO$_2$ plumes remain well separated. More recent studies have examined pressure interference for different well configurations and injection strategies \citep{wijaya2024dynamic} and have emphasized the importance of pressure space as a shared and potentially limiting resource for large-scale CCS deployment \citep{bump2024pressure,ougiersimonin2026pressure}. 
Game-theoretic studies have examined how the injection strategies affect the amount of CO$_2$ each project can store when operators share this pressure space \citep{pettersson2025cooperative,chen2026optimal,pettersson2026risk}.
\citet{tveit2025hierarchical} investigated regional pressure interference in multi-site CO$_2$ storage in the Troll Aquifer and developed a hierarchical framework for linking regional and site-scale models. \citet{deluca2025regional} modeled large-scale CO$_2$ injection across multiple storage licenses in the Bunter Sandstone of the Silverpit Basin and examined the effects of reservoir connectivity and boundary conditions on regional pressure evolution and brine flow. \citet{yamamura2026basin} developed a basin-scale model of the Broom Creek Formation in North Dakota, and quantified the interactions between five projects with a total target injection rate of 30~Mt~CO$_2$/year. An uncertainty assessment was also performed in this study.

A key challenge with basin-scale models, however, is to provide reliable predictions given the high degree of geological uncertainty. Model-based history matching, which entails the application of data assimilation procedures to give history matched/posterior geological models, provides a means of reducing this uncertainty by conditioning models to observation data. Recent studies have increasingly incorporated deep learning into model-based history matching workflows for CO$_2$ storage. Here we mention a few recent studies (this discussion is by no means exhaustive). \citet{seabra2024ai} coupled Fourier neural operator and transformer U-Net surrogate models with ensemble- and optimization-based data assimilation to accelerate the updating of uncertain reservoir models. \citet{han2024surrogate} incorporated a recurrent deep-learning surrogate into a hierarchical Markov chain Monte Carlo (MCMC) framework to infer geological metaparameters and realizations from monitoring-well data. The use of surface displacement data has also been incorporated into deep learning-based data assimilation workflows \citep{tang2022coupled, tang2022insar, han2025accelerated}.
%\citep{meng_tang_ijggc_2022, lbl_study_2022?, yifu_han_ges_2025}. 
\citet{sakai2025plume} developed a deep-learning-based data assimilation workflow for the Illinois Basin-Decatur Project, using distributed pressure and temperature measurements to calibrate reservoir models and predict subsequent CO$_2$ plume evolution. \citet{wang2025deep} developed surrogate models for monitoring-well and 4D seismic data and integrated both data types within a hierarchical MCMC history matching framework. Deep generative models have also been used to parameterize complex geological structures for model-based history matching for GCS and other subsurface applications \citep{bao2024storage, difederico2026latent3D, jo2026singan}.

The model-based approaches discussed above may be challenging and potentially impractical to apply at the basin scale. This is because data are very sparse, and the detailed cell-by-cell geomodel properties are of less interest than project and basin-scale quantities. Data-space inversion (DSI) provides an alternative approach for history matching. In DSI, all simulations are performed with prior models. By prior models, we mean geologically plausible, non-history-matched geomodels characterized by parameters sampled from predefined (prior) ranges. Posterior (history matched) predictions of the target QoIs are then generated directly, within a Bayesian framework, from prior simulation results and observations. In other words, these methods provide history-matched responses (QoIs) without constructing history-matched geological models. 

\citet{sun2017dataspace, sun2019dataspace} introduced the DSI framework within an oil production setting and later extended it to treat GCS problems. \citet{lima2020dataspace} introduced ensemble-based posterior sampling within DSI. Deep learning-based parameterizations have been incorporated into DSI to represent different types of data and the complex correlations between these data types. In particular, \citet{jiang2021recurrent} developed a recurrent autoencoder parameterization with long short-term memory (LSTM) layers to represent correlated time-series data, and \citet{xiao2023deep} applied a deep convolutional autoencoder to parameterize spatio-temporal CO$_2$ plume data for DSI-based predictions. \citet{jiang2024} developed a spatio-temporal DSI framework for geological carbon storage using an adversarial autoencoder with convolutional LSTM layers to represent time-dependent pressure and CO$_2$ saturation fields. \citet{he2026fault} recently extended DSI to coupled flow-geomechanics problems, using a variational autoencoder to parameterize pressure, stress, and strain fields and to predict fault slip tendency from pressure and strain observations. DSI has also been used for a range of other applications, including geothermal modeling~\citep{debeer2025geothermal}, conventional and fractured oil reservoirs~\citep{liu2021improved}, and steam-drive systems~\citep{gong2021steam}.

Despite the advances in deep learning and data assimilation methodologies, basin-scale studies have focused primarily on forward simulation of interacting storage projects, while data-assimilation investigations have mainly targeted single (standalone) projects. To our knowledge, interactions among multiple storage projects at the basin scale have received little attention in either model-based or DSI-based history matching. Our work in this paper addresses this gap by introducing a basin-scale DSI framework for posterior prediction of project-scale interactions under hierarchical geological uncertainty. By hierarchical uncertainty, we mean that high-level geological and geomechanical parameters (e.g., average and standard deviation of log-permeability, correlation lengths, and Young's modulus) are uncertain, in addition to the detailed cell-by-cell properties of each realization. To our knowledge, this is the first study that addresses basin-scale history matching in a Bayesian framework, under hierarchical geological uncertainty, for multiple interacting storage projects.

We consider an idealized basin containing nine interacting storage projects in a \(3\times3\) arrangement. Similar regular spatial partitions have been used in previous basin-scale studies to model neighboring storage projects \citep{jahediesfanjani2018estimating,plampin2023dynamic,chen2026optimal}. A total of 5000 prior geomodels are generated by sampling the high-level metaparameters and then using geostatistical software to generate realizations. Coupled flow-geomechanics simulations are performed, using the tNavigator simulator \citep{tNavigator}, to provide prior flow responses for these models. We introduce several new treatments within the DSI framework. These include a multimodal Wasserstein autoencoder (WAE), which provides a low-dimensional parameterization of the time-series of the dynamic responses along with the geological metaparameters, in combination with a real-valued non-volume-preserving (RealNVP) normalizing flow that maps the WAE latent representation to Gaussian-distributed variables. 
We refer to the WAE--RealNVP combination as the data parameterization.
We employ Sequential Monte Carlo (SMC) sampling, which has not been previously used with DSI, to generate posterior predictions for injection rates, interproject brine fluxes, project-average pressures, surface displacements, pressure interactions, and geological metaparameters. We also investigate the extent to which different observation data constrain these posterior predictions.

This paper proceeds as follows. In Section~\ref{sec:geomodel_simulation_setup}, we describe the hierarchically uncertain basin-scale CO$_2$ storage model and simulation setup. The DSI formulation, multimodal WAE--RealNVP parameterization, and SMC sampling procedure are presented in Section~\ref{sec:method}. DSI history matching results for two synthetic true models, including posterior predictions of the target QoIs and geological metaparameters and an assessment of the impact of monitoring data, are provided in Section~\ref{sec:results}. A summary of our main findings and suggestions for future work appear in Section~\ref{sec:conclusions}. Additional technical details on the data parameterization and DSI results are provided in online Supplementary Material (SM).

\section{Geomodel and simulation setup}\label{sec:geomodel_simulation_setup}

\begin{figure}[htbp]
    \centering
    \includegraphics[width=1\textwidth]{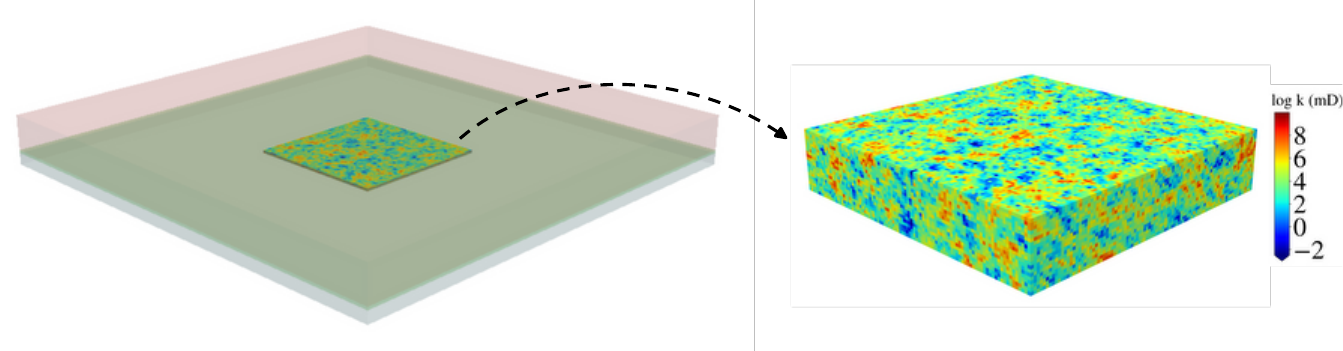}
    \caption{Full simulation domain (left) and a storage aquifer realization (right). Full domain spans 100~km $\times$ 100~km $\times$ 2122~m and storage region spans 30~km $\times$ 30~km $\times$ 122~m. Color bar shows log permeability (with permeability in mD). The realization on the right corresponds to true model~1.}
    \label{fig:geomodel}
\end{figure}

In this work, we consider synthetic, basin-scale CO$_2$ storage systems. We simulate coupled flow and geomechanics, so the models also incorporate extensive basement rock and caprock regions. Our models are in some ways idealized (square domains, no faults or pinchouts, wells in the middle of each project), though they do contain many of the complexities of actual systems and thus allow us to study the interactions between multiple projects. The model domain is shown in Fig.~\ref{fig:geomodel}. The overall system consists of a central storage aquifer, a large surrounding region, overlying caprock, and underlying basement. The central storage aquifer, where CO$_2$ is injected, spans 30~km $\times$ 30~km $\times$ 122~m. This region, which is discretized uniformly into 93 $\times$ 93 $\times$ 20~cells (total of 172,980~cells), contains nine distinct storage projects. The full (basin-scale) domain extends for 100~km $\times$ 100~km $\times$ 2122~m and is discretized into 103 $\times$ 103 $\times$ 30~cells (total of 318,270~cells). To reduce computational cost, coarser gridding is used outside the storage aquifer, with cell sizes increasing with lateral distance away from the aquifer.

Heterogeneous multi-Gaussian log-permeability (${\log k}$) and porosity ($\phi$) fields are generated for the storage aquifer using SGeMS~\citep{remy2009applied}. An example realization is shown on the right in Fig.~\ref{fig:geomodel}. Uncertainty is represented at two levels. Specifically, we define a set of uncertain higher-level geological metaparameters (or hyperparameters) along with cell-to-cell level heterogeneity for each realization. The metaparameters considered here include the mean and standard deviation of log-permeability ($\mu_{\log k}$ and $\sigma_{\log k}$), the coefficients $d$ and $e$ in the porosity-permeability relationship ($\phi = d \log k + e$), correlation lengths in the $x$, $y$, and $z$ directions ($l_x$, $l_y$, $l_z$) as well as the variogram azimuth and dip angle, and Young's modulus ($E$).

\begin{table}[h]
    \centering
    \caption{Parameters for geomodel setup.}
    \label{Table: params}
    \setlength{\tabcolsep}{4pt}
    \begin{tabular}{@{}c@{}}
    \resizebox{\textwidth}{!}{%
    \begin{tabular}{ccccc}
    %\begin{tabular}{c >{\centering\arraybackslash}m{4cm} c c c}
    \hline
     & Parameter & \begin{tabular}{@{}c@{}}Prior distribution\\or fixed value\end{tabular} & True model 1 & True model 2 \\
    \hline
    \multirow{9}{*}{Storage aquifer}
    & Mean of log-permeability ($\mu_{\log k}$, $k$ in mD) & $U(3, 5)$ & 3.739 & 3.764 \\
    & Standard deviation of log-permeability ($\sigma_{\log k}$) & $U(1.5, 2.5)$ & 1.726 & 1.541 \\
    & Parameter $d$ relating porosity to log-permeability  & $U(0.02, 0.04)$ & 0.02434 & 0.03878 \\
    & Parameter $e$ relating porosity to log-permeability  & $U(0.06, 0.08)$ & 0.06964 & 0.06438 \\
    & Correlation length in $x$ direction ($l_x$) & $U(5, 15)$~cells & 8.180~cells & 7.910~cells \\
    & Correlation length in $y$ direction ($l_y$) & $U(5, 15)$~cells & 5.415~cells & 8.890~cells \\
    & Correlation length in $z$ direction ($l_z$) & $U(3, 5)$~cells & 4.015~cells & 4.984~cells \\
    & Azimuth & $U(30^\circ, 45^\circ)$ & $32.71^\circ$ & $39.59^\circ$ \\
    & Dip angle & $U(30^\circ, 45^\circ)$ & $43.06^\circ$ & $41.35^\circ$ \\
    \hline
    \multirow{2}{*}{Caprock}
    & Permeability & 0.001~mD & 0.001~mD & 0.001~mD \\
    & Porosity & 0.08 & 0.08 & 0.08 \\
    \hline
    \multirow{2}{*}{Basement}
    & Permeability & 2.3~mD & 2.3~mD & 2.3~mD \\
    & Porosity & 0.09 & 0.09 & 0.09 \\
    \hline
    \multirow{2}{*}{Surrounding region}
    & Permeability & 10~mD & 10~mD & 10~mD \\
    & Porosity & 0.2 & 0.2 & 0.2 \\
    \hline
    \multirow{4}{*}{Full domain}
    & Permeability anisotropy ratio $\left(k_z/k_x\right)$ & 0.1 & 0.1 & 0.1 \\
    & Young's modulus ($E$) & $U(5, 20)$~GPa & 14.39~GPa & 17.86~GPa \\
    & Poisson ratio ($\nu$) & 0.25 & 0.25 & 0.25 \\
    & Biot coefficient ($\alpha$) & 1 & 1 & 1 \\
    \hline
    \end{tabular}%
    }
    \end{tabular}
\end{table}

The uncertain parameters and their (uniform) prior ranges are listed in Table~\ref{Table: params}. These values are adapted from previous studies that modeled the Illinois Basin~\citep{jiang2024,han2025accelerated}. 
The permeability anisotropy ratio ($k_z/k_x$, with $k_x = k_y$), Poisson ratio ($\nu$), and Biot coefficient ($\alpha$) are constant across all realizations. Porosity and permeability in the caprock, basement, and surrounding region are also fixed. If necessary we could treat some or all of these fixed parameters as uncertain (or include additional uncertain parameters), though this might require us to simulate more models for WAE training. 

Two synthetic true models will be considered in the DSI assessments in Section~\ref{sec:results}. These models, obtained by sampling the prior parameter distributions, correspond to different flow behaviors, particularly in terms of brine fluxes across project boundaries. The parameter values for True models~1 and~2 are provided in Table~\ref{Table: params}.

%In Case~1, these fluxes lie within the prior $\mathrm{P}_{10}$--$\mathrm{P}_{90}$ ranges, while in Case~2, the fluxes across several boundaries fall below the prior $\mathrm{P}_{10}$. 

\begin{figure}[htbp]
    \centering
    \includegraphics[width=0.8\textwidth]{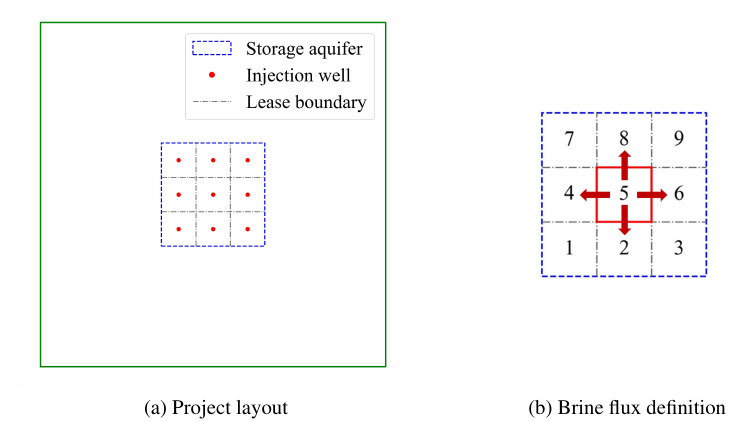}
    \caption{Schematic of the nine CO$_2$ storage projects within the basin and convention for positive brine fluxes for Project~5.}
    \label{fig:project and brine schematic}
\end{figure}

The nine individual CO$_2$ storage projects within the storage aquifer are shown in Fig.~\ref{fig:project and brine schematic}(a). The lease areas for each project are the same size (10~km $\times$ 10~km), with lease boundaries indicated by the gray dash-dot lines. These boundaries partition the domain, but they do not affect aquifer properties or boundary conditions. The idealized spatial partitions considered here are similar to those used in previous basin-scale storage studies~\citep{jahediesfanjani2018estimating,plampin2023dynamic,chen2026optimal}. Partitions of this type are in fact representative of storage project areas in some real cases, e.g., those delineated for carbon sequestration hubs in Alberta, Canada~\citep{alberta_ccs_hubs}. It is important to note, however, that storage facility permitting and lease area requirements vary by country (or by state/province in the US and Canada), so models of this exact type are not applicable in all settings. We believe, however, that our basic approach could be readily modified to treat a range of lease types.

Each project contains one centrally located, fully penetrating vertical injection well, as indicated by the red circles in Fig.~\ref{fig:project and brine schematic}(a). All wells start injecting at the same time. These wells are specified to inject 2.0~Mt~$\text{CO}_2$ per year for 50~years, with a maximum bottom-hole pressure (BHP) of 23~MPa. This maximum BHP corresponds to about 50\% above the initial reservoir pressure. The project numbering and brine flux sign convention for Project~5 are shown in Fig.~\ref{fig:project and brine schematic}(b). For Project~5, brine can migrate to or from Projects~2, 4, 6, and~8. With our sign convention, positive flux represents brine flowing from Project~5 into other projects, while negative flux denotes flow into the Project~5 domain.

\begin{figure}[htbp]
    \centering
    \includegraphics[width=1\textwidth]{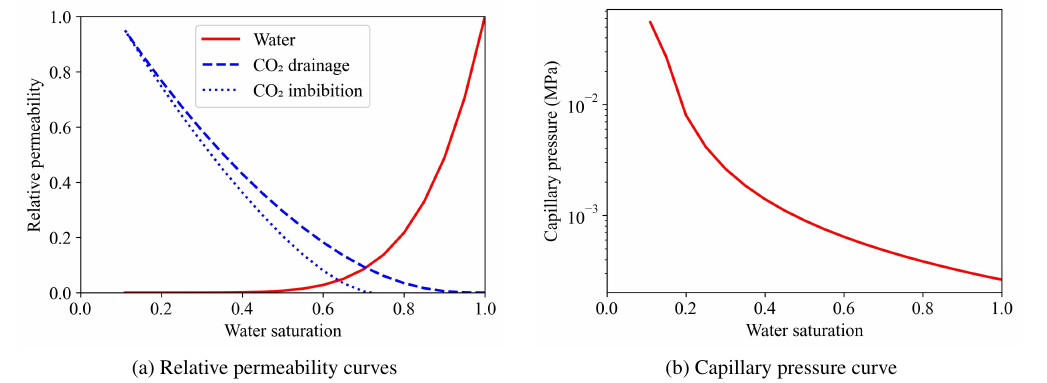}
    \caption{Relative permeability and capillary pressure curves used in the simulations. Capillary pressure curve corresponds to $\phi = 0.2$ and $k = 10$~mD.}
    \label{fig:relperm and cappres}
\end{figure}

We perform $\text{CO}_2$-brine two-phase coupled flow-geomechanics simulations using the CO2STORE module in \texttt{tNavigator}~\citep{tNavigator}. The relative permeability curves, which include drainage-imbibition hysteresis, are shown in Fig.~\ref{fig:relperm and cappres}(a). Capillary pressure is described by the Brooks-Corey model~\citep{saadatpoor2010new}, and its dependence on permeability and porosity is incorporated through the Leverett J-function. An example capillary pressure curve for a grid block with $\phi=0.2$ and $k=10$~mD is shown in Fig.~\ref{fig:relperm and cappres}(b).

At the center of the storage aquifer (1561~m depth), the initial pressure and temperature are 16~MPa and $55^{\circ}\text{C}$~\citep{jiang2024}. No-flow is specified on all boundaries of the full domain. For the geomechanical component of the simulations, roller boundary conditions are imposed on the lateral faces and bottom surface, meaning there is no displacement normal to these surfaces. The top surface is treated as a free boundary. 
Each \texttt{tNavigator} coupled flow-geomechanics simulation performed in this study takes about 30~minutes on an AMD EPYC-7543 32-Core CPU.

\begin{figure}[htbp]
    \centering
    \includegraphics[width=0.3\textwidth]{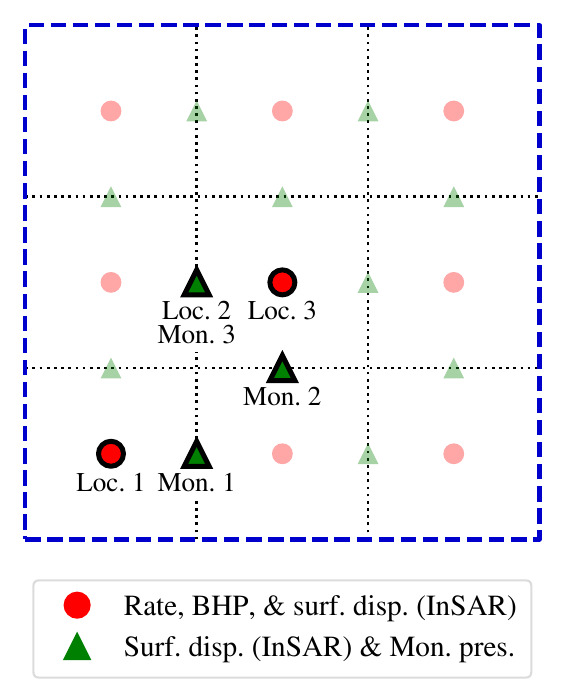}
    \caption{Map view of the observation locations within the nine-project model. Red circles denote injection rate, BHP, and surface displacement (InSAR) observations, and green triangles denote observation locations for surface displacement and reservoir pressure. Surface and subsurface measurements at the same horizontal position share a single marker. Selected locations used in subsequent figures are labeled and outlined in black.}
    \label{fig:location}
\end{figure}

The observation locations are shown in map view in Fig.~\ref{fig:location}. Injection rates and BHPs are recorded at the nine injection wells. Surface displacement is evaluated at the Earth's surface directly above the nine injectors and at the midpoints of the 12 internal project boundaries. In some cases, reservoir pressure is also monitored at these boundary midpoints near the vertical center of the storage aquifer, at a depth of approximately 1561~m. Surface and subsurface observation points at the same horizontal coordinates share a single marker in the figure. Specific locations discussed later (in Section~\ref{sec:results}) are labeled and outlined in black.

\begin{figure}[htbp]
    \centering
    \includegraphics[width=1\textwidth]{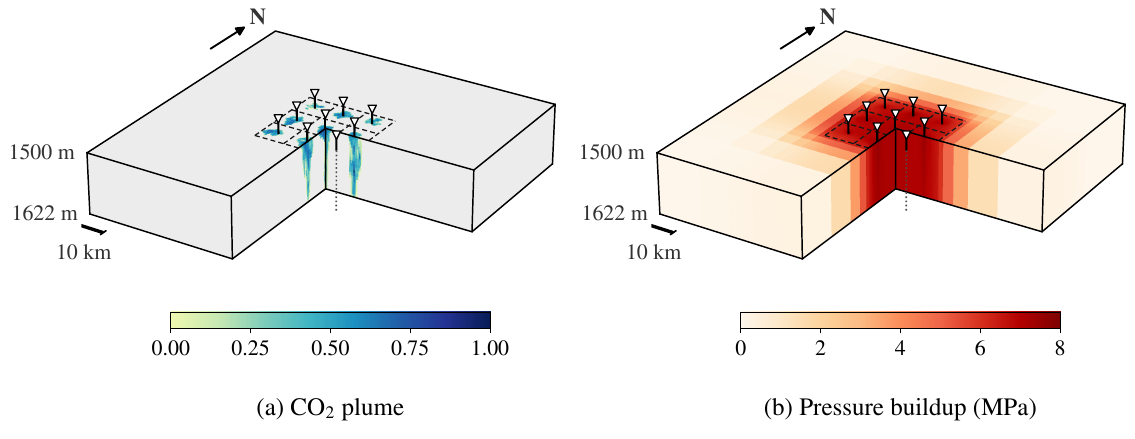}
    \caption{Spatial distributions of (a) CO$_2$ saturation and (b) pressure buildup over the full lateral extent of the model domain at Year~50. Only the depth interval of the storage aquifer is shown, and the vertical scale is exaggerated for clarity. Inverted triangles indicate injection wells, and dashed lines mark the project boundaries.}
    \label{fig:plume_pressure}
\end{figure}

\begin{figure}[htbp]
    \centering
    \includegraphics[width=1\textwidth]{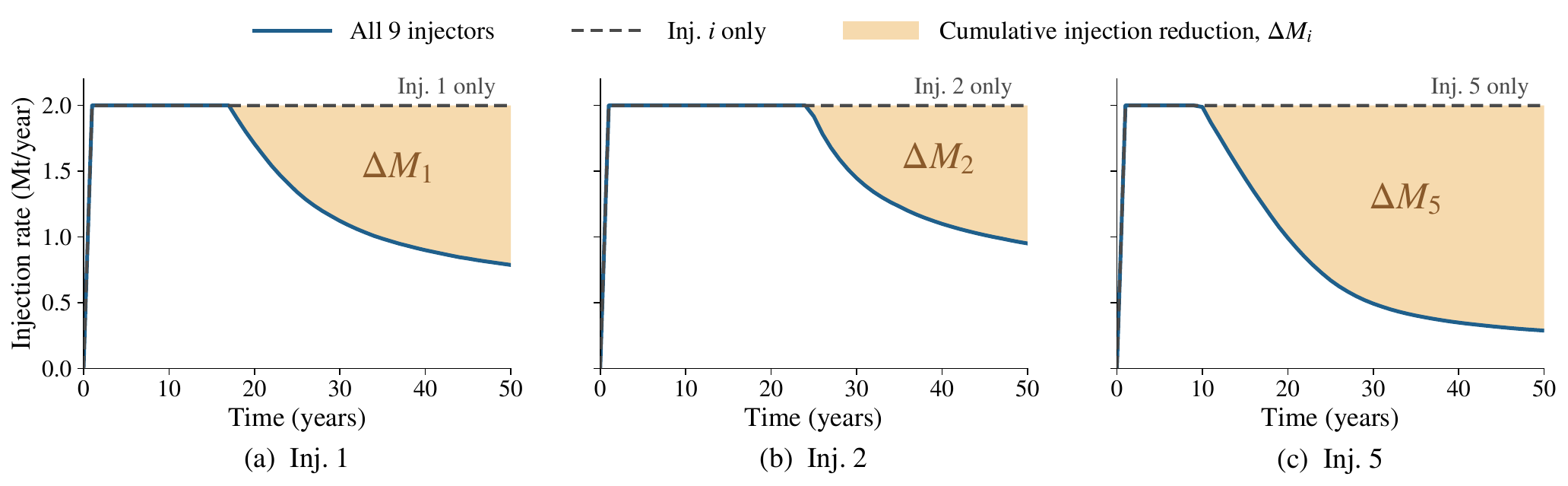}
    \caption{Comparison of CO$_2$ injection rates for (a) Injector~1, (b) Injector~2, and (c) Injector~5. Solid blue lines show the results for the scenario considered in this study (with all nine injectors operating simultaneously), while dashed gray lines correspond to simulations with only the respective injector operating. Shaded areas represent the reduction in cumulative CO$_2$ injection mass ($\Delta M_i$) due to interproject interference.}
    \label{fig:multi_project}
\end{figure}

Simulation results for a typical model (in this case for true model~1, shown in Fig.~\ref{fig:geomodel}) at year~50 are provided in Fig.~\ref{fig:plume_pressure}. We see that the CO$_2$ plumes essentially stay within the individual project boundaries, though pressure effects extend well beyond these boundaries. This large-scale pressure propagation leads to interference between projects. This interference is quantified in Fig.~\ref{fig:multi_project}, where we compare the injection rates for Injectors~1, 2, and~5 in the nine-project scenario to those from isolated (individual) operations. When simulated individually, each well successfully reaches its target rate of 2.0~Mt/year (after a brief startup period). However, with all nine injectors operating simultaneously, pressure interactions cause the wells to reach their BHP limits before the end of the injection period, leading to declines in injection rate. This decline begins earliest for Injector~5, in the central project. The shaded area in each plot represents the total reduction in cumulative mass of injected CO$_2$ ($\Delta M_i$) over the 50-year injection period relative to the single-injector scenario. This reduction is significant for all three wells, though it is clearly the largest for Injector~5.

\section{Data-space inversion framework}
\label{sec:method}

The basin-scale simulations described in Section~\ref{sec:geomodel_simulation_setup} provide an ensemble of system responses under geological uncertainty. In this section, we present a data assimilation procedure that incorporates the available operational and monitoring data to reduce uncertainty in the quantities of interest (QoIs). We first discuss the DSI formulation and then describe the SMC sampling and data parameterization procedures.

\subsection{Basic data-space inversion formulation}
\label{sec:dsi_formulation}

Some of the QoIs considered in this study, namely brine fluxes and project-average pressures, cannot be directly observed. However, their statistical relationship with observable system responses, such as injection rates, BHPs, surface displacements, and monitoring-well pressures, can be characterized from the ensemble of prior simulation results. DSI uses these prior simulation results to jointly represent the observable responses and prediction quantities in data space \citep{sun2017dataspace,sun2019dataspace,jiang2024}. The observation data are then incorporated through Bayesian conditioning to generate posterior predictions, without constructing posterior geological models.

The DSI framework begins with the ensemble of $N_r$ sets of prior simulation results, as described in Section~\ref{sec:geomodel_simulation_setup}. For each realization $i$, the selected simulation outputs (e.g., time series of BHPs, injection rates, surface displacements, brine fluxes, etc.) are concatenated into a full data vector $\mathbf{d}^{(i)}$,
\begin{equation}
    \mathbf{d}^{(i)} = \begin{bmatrix}\mathbf{y}^{(i)} \\ \mathbf{q}^{(i)}\end{bmatrix}, \qquad i=1,\ldots,N_r,
    \label{eq:dsi_data_vector}
\end{equation}
where $\mathbf{y}^{(i)}\in\mathbb{R}^{N_y}$ contains the time series of potentially observable quantities and $\mathbf{q}^{(i)}\in\mathbb{R}^{N_q}$ contains prediction quantities. Thus, $\mathbf{d}^{(i)}\in\mathbb{R}^{N_d}$, with $N_d=N_y+N_q$. Both $\mathbf{y}^{(i)}$ and $\mathbf{q}^{(i)}$ contain all selected time steps included in the data vector.

Observations corresponding to particular components of $\mathbf{y}$ are available in the history-matching period. 
We denote the observed data as $\mathbf{d}_{\mathrm{obs}}\in\mathbb{R}^{N_{\mathrm{obs}}}$, where $N_{\mathrm{obs}}$ is the number of observations. In reality, $\mathbf{d}_{\mathrm{obs}}$ would be directly obtained from field measurements. Here we consider synthetic models, so $\mathbf{d}_{\mathrm{obs}}$ derives from the simulation of a ``true'' simulation model. We denote the full data vector for the true system as $\mathbf{d}_{\mathrm{true}}\in\mathbb{R}^{N_d}$. The observed data are now given by 
\begin{equation}
    \mathbf{d}_{\mathrm{obs}} = \mathbf{H}\mathbf{d}_{\mathrm{true}} + \boldsymbol{\epsilon}.
    \label{eq:dsi_observation_data}
\end{equation}
Here $\mathbf{H}\in\mathbb{R}^{N_{\mathrm{obs}}\times N_d}$ is a selection matrix that extracts the entries corresponding to the $N_{\mathrm{obs}}$ observations from the full data vector, and $\boldsymbol{\epsilon}\in\mathbb{R}^{N_{\mathrm{obs}}}$ represents measurement error (noise). We assume that $\boldsymbol{\epsilon}$ follows a Gaussian distribution,
\begin{equation}
    \boldsymbol{\epsilon} \sim \mathcal{N}\left(\mathbf{0},\mathbf{C}_{\mathrm{D}}\right),
    \label{eq:dsi_observation_error}
\end{equation}
where $\mathbf{C}_{\mathrm{D}}\in\mathbb{R}^{N_{\mathrm{obs}}\times N_{\mathrm{obs}}}$ is the observation-error covariance matrix. Here we assume independent measurement errors, which means $\mathbf{C}_{\mathrm{D}}$ is a diagonal matrix.

The full data vector, containing multiple (concatenated) time series, is typically high-dimensional and non-Gaussian. Performing posterior sampling directly in the original data space is computationally inefficient and incompatible with the Gaussian assumptions in many data assimilation methods.
To address these issues, we map the full data vector into a low-dimensional, (approximately) standard Gaussian latent variable  $\boldsymbol{\xi}\in\mathbb{R}^{N_\xi}$. The data parameterization, described later, combines a WAE with a RealNVP normalizing flow. The WAE jointly represents the time-series data and metaparameters in a low-dimensional latent space, and the RealNVP transformation maps the WAE latent representation $\bf{z}$ to the Gaussian sampling coordinates $\boldsymbol{\xi}=T(\bf{z})$. The inverse mapping from $\boldsymbol{\xi}$ to the reconstructed full data vector is expressed as
\begin{equation}
    \widehat{\mathbf{d}}(\boldsymbol{\xi}) = f_{\mathrm{dec}}^x\!\left[T^{-1}(\boldsymbol{\xi})\right],
    \label{eq:dsi_decoder}
\end{equation}
where $T^{-1}$ denotes the inverse RealNVP map from the Gaussian sampling coordinates to the WAE latent space, and $f_{\mathrm{dec}}^x$ is the time-series branch of the WAE decoder.

Model error arises from the (slight) mismatch between the original simulation data and the data reconstructed from the learned parameterization. Because the RealNVP transformation is invertible, the model error considered here arises only from the WAE reconstruction. Model error is quantified based on the components of $\mathbf{d}$ corresponding to observed data (i.e., in observation space) over the test set. The test set, introduced in Section~\ref{subsec:dsi_summary}, is an independent ensemble of models used to evaluate the accuracy of the WAE. Following the procedure applied by \citet{han2025accelerated}, for test realization $n$, model error $\boldsymbol{\epsilon}_{\mathrm{m},n}\in\mathbb{R}^{N_{\mathrm{obs}}}$ is given by
\begin{equation}
    \boldsymbol{\epsilon}_{\mathrm{m},n} = \mathbf{H}\mathbf{d}^{(n)} - \mathbf{H}\widehat{\mathbf{d}}^{(n)}, \qquad n=1,\ldots,N_{\mathrm{test}},
    \label{eq:dsi_reconstruction_error}
\end{equation}
where $\mathbf{d}^{(n)}$ and $\widehat{\mathbf{d}}^{(n)}$ are the simulation result and the surrogate reconstruction result for realization $n$, and $N_{\mathrm{test}}$ is the number of test realizations. The corresponding model-error covariance matrix is estimated as
\begin{equation}
    \mathbf{C}_{\mathrm{m}} = \frac{1}{N_{\mathrm{test}}-1}\sum_{n=1}^{N_{\mathrm{test}}}\left(\boldsymbol{\epsilon}_{\mathrm{m},n}-\overline{\boldsymbol{\epsilon}}_{\mathrm{m}}\right)\left(\boldsymbol{\epsilon}_{\mathrm{m},n}-\overline{\boldsymbol{\epsilon}}_{\mathrm{m}}\right)^{\mathrm{T}},
    \label{eq:dsi_reconstruction_covariance}
\end{equation}
where $\overline{\boldsymbol{\epsilon}}_{\mathrm{m}}=N_{\mathrm{test}}^{-1}\sum_{n=1}^{N_{\mathrm{test}}}\boldsymbol{\epsilon}_{\mathrm{m},n}$ is the mean reconstruction error over the test set. Assuming that the measurement and model errors are independent, the total error covariance matrix is
\begin{equation}
    \mathbf{C}_{\mathrm{tot}} = \mathbf{C}_{\mathrm{D}} + \mathbf{C}_{\mathrm{m}},
    \label{eq:dsi_total_covariance}
\end{equation}
where $\mathbf{C}_{\mathrm{tot}}\in\mathbb{R}^{N_{\mathrm{obs}}\times N_{\mathrm{obs}}}$.

By Bayes' theorem, the posterior density of $\boldsymbol{\xi}$ conditioned on $\mathbf{d}_{\mathrm{obs}}$ is
\begin{equation}
    p\left(\boldsymbol{\xi}\mid\mathbf{d}_{\mathrm{obs}}\right) \propto p\left(\mathbf{d}_{\mathrm{obs}}\mid\boldsymbol{\xi}\right)p\left(\boldsymbol{\xi}\right),
    \label{eq:dsi_latent_posterior}
\end{equation}
where $p(\boldsymbol{\xi})$ is the standard Gaussian prior density and $p(\mathbf{d}_{\mathrm{obs}}\mid\boldsymbol{\xi})$ is the likelihood. Under the Gaussian error assumption,
\begin{equation}
    p\left(\mathbf{d}_{\mathrm{obs}}\mid\boldsymbol{\xi}\right) \propto \exp\!\left[-\frac{1}{2}\left(\mathbf{H}\widehat{\mathbf{d}}(\boldsymbol{\xi})-\mathbf{d}_{\mathrm{obs}}\right)^{\mathrm{T}}\mathbf{C}_{\mathrm{tot}}^{-1}\left(\mathbf{H}\widehat{\mathbf{d}}(\boldsymbol{\xi})-\mathbf{d}_{\mathrm{obs}}\right)\right].
    \label{eq:dsi_likelihood}
\end{equation}
Note that $\mathbf{C}_{\mathrm{tot}}$ appears here in place of the usual $\mathbf{C}_{\mathrm{D}}$ since we account for model error in our data assimilation. By generating samples of $p\left(\boldsymbol{\xi}\mid\mathbf{d}_{\mathrm{obs}}\right)$ and then applying Eq.~\ref{eq:dsi_decoder},  posterior samples of the full data vector are obtained. These posterior samples are generated using SMC, which we now describe.

\subsection{Sequential Monte Carlo sampling}
\label{subsec:SMC}

A variety of sampling strategies have been adopted for posterior prediction within the DSI framework. Early DSI studies applied optimization-based methods such as randomized maximum likelihood (RML) \citep{sun2017dataspace,sun2019dataspace}. To reduce the high computational cost of optimization, ensemble-based algorithms like ESMDA were later introduced \citep{lima2020dataspace,jiang2024,he2026fault}. Despite its computational efficiency, ESMDA entails assumptions of linearity and Gaussianity, which are not strictly satisfied in many cases. For example, with VAE-type encodings, the latent variables are not exactly Gaussian (though they are ``close'') and the mapping is highly nonlinear.

In this study, we instead use a sequential Monte Carlo (SMC) method for the posterior sampling in Eq.~\ref{eq:dsi_latent_posterior}. The MCMC step in the SMC variant applied here benefits from the near-Gaussianity of the latent variables, but the overall method is much less sensitive to non-Gaussian and nonlinear effects than ensemble-Kalman methods \citep{difederico2026data}. In SMC, we represent the target distribution using a population of particles that progressively evolves from the prior to the posterior through a sequence of intermediate distributions \citep{chopin2002sequential,delmoral2006sequential}. This gradual likelihood tempering reduces weight collapse when the posterior differs substantially from the prior. The particle-based structure also allows the sampling computations to be parallelized. SMC-based methods have been used in a variety of Bayesian inference problems, including subsurface applications. For geological carbon storage, \citet{teng2025likelihood} recently applied an SMC-based approximate Bayesian computation procedure to infer geological hyperparameters and ESMDA to update permeability fields. Their formulation is likelihood-free, while the likelihood in our case is available explicitly through Eq.~\ref{eq:dsi_likelihood}, so there are some differences between that method and the approach here.

The gradual transition from the prior $p(\boldsymbol{\xi})$ to the target posterior is discretized into a sequence of intermediate tempered distributions
\begin{equation}
    \pi_k(\boldsymbol{\xi}) = \frac{1}{Z_k}p(\boldsymbol{\xi}) L(\boldsymbol{\xi})^{\gamma_k}, \qquad 0 = \gamma_0 < \gamma_1 < \cdots < \gamma_K = 1.
    \label{eq:smc_tempered_target}
\end{equation}
Here $k=0,\ldots,K$ denotes the tempering stage, $K$ is the final stage, $L(\boldsymbol{\xi})=p(\mathbf{d}_{\mathrm{obs}}\mid\boldsymbol{\xi})$, $\gamma_k$ is the tempering exponent, and $Z_k$ is the normalizing constant. Thus, $\pi_0(\boldsymbol{\xi})=p(\boldsymbol{\xi})$ is the standard Gaussian prior, and $\pi_K(\boldsymbol{\xi})$ is the target posterior. The SMC procedure is initialized with $N_p$ independent particles drawn from the prior, each assigned an initial weight of $1/N_p$.

At stage $k$, the tempering exponent is increased ($\gamma_k=\gamma_{k-1}+\Delta\gamma_k$) and particles from the previous stage $k-1$ are reweighted. Each weighting stage begins with equally weighted particles, either from the initial prior sample or from resampling at the previous stage. The updated weights are given by
\begin{equation}
    \widetilde{w}_k^{(i)} = L\!\left(\boldsymbol{\xi}_{k-1}^{(i)}\right)^{\Delta\gamma_k}, \qquad w_k^{(i)} = \frac{\widetilde{w}_k^{(i)}}{\sum_{j=1}^{N_p}\widetilde{w}_k^{(j)}}, \qquad i = 1,\ldots,N_p,
    \label{eq:smc_weights}
\end{equation}
where $\boldsymbol{\xi}_{k-1}^{(i)}$ denotes particle $i$ at stage $k-1$. To quantify the weight concentration, we compute the effective sample size, denoted $N_{\mathrm{eff}}$, given by
\begin{equation}
    N_{\mathrm{eff}}(\Delta\gamma_k) = \frac{\left[\sum_{i=1}^{N_p}L\!\left(\boldsymbol{\xi}_{k-1}^{(i)}\right)^{\Delta\gamma_k}\right]^2}{\sum_{i=1}^{N_p}L\!\left(\boldsymbol{\xi}_{k-1}^{(i)}\right)^{2\Delta\gamma_k}}.
    \label{eq:smc_ess}
\end{equation}
The tempering exponent $\gamma_k$ is selected adaptively to satisfy $N_{\mathrm{eff}}=\eta N_p$, where $\eta\in(0,1)$ is a prescribed fraction. If setting $\gamma_k=1$ gives $N_{\mathrm{eff}}\geq\eta N_p$, the remaining likelihood is incorporated in a final single step. Otherwise, $\Delta \gamma_k$ is determined by performing a scalar root search.

For intermediate stages where $\gamma_k<1$, systematic resampling is performed using the normalized weights. This produces an equally weighted population through weight-proportional replication. Since resampling can create repeated particles, each particle is perturbed through a sequence of preconditioned Crank--Nicolson (pCN) MCMC moves targeting $\pi_k$ \citep{cotter2013mcmc}. Given the current state $\boldsymbol{\xi}$, a proposal $\boldsymbol{\xi}^{\ast}$ is generated as
\begin{equation}
    \boldsymbol{\xi}^{\ast} = \sqrt{1-\beta^2}\,\boldsymbol{\xi} + \beta\boldsymbol{\zeta}, \qquad \boldsymbol{\zeta}\sim\mathcal{N}(\mathbf{0},\mathbf{I}_{N_\xi}),
    \label{eq:smc_pcn_proposal}
\end{equation}
where $\boldsymbol{\zeta}$ is an independent standard Gaussian perturbation and $\beta\in(0,1]$ controls the proposal size. The acceptance probability of the new proposal $\boldsymbol{\xi}^{\ast}$ is given by Metropolis--Hastings criterion, i.e.,
\begin{equation}
    \alpha_k(\boldsymbol{\xi},\boldsymbol{\xi}^{\ast}) = \min\!\left\{1,\left[\frac{L(\boldsymbol{\xi}^{\ast})}{L(\boldsymbol{\xi})}\right]^{\gamma_k}\right\}.
    \label{eq:smc_pcn_acceptance}
\end{equation}
If a proposal is rejected, the particle retains its current state. After a fixed number of moves, the final state of each Markov chain is retained as the updated particle. 

The reweighting, resampling, and mutation steps are repeated until the tempering exponent reaches $\gamma_K=1$. In our implementation, the final reweighting step is followed directly by termination. Thus, $\boldsymbol{\xi}_K^{(i)}=\boldsymbol{\xi}_{K-1}^{(i)}$, and the updated normalized weights $w_K^{(i)}$ are retained. Each final particle is then mapped back to the original data space using Eq.~\ref{eq:dsi_decoder}. 

In the results in this paper, we use $N_p=2000$, $\eta=0.5$, and 100 pCN steps per particle at each intermediate stage. These settings are chosen to balance computational efficiency with posterior representation and particle mixing. The pCN proposal parameter $\beta$ is selected separately for each synthetic true case to achieve an acceptance rate of approximately 20\%.

\subsection{WAE--RealNVP parameterization}
\label{subsec:wae}

\begin{figure}[htbp]
    \centering
    \includegraphics[width=\textwidth]{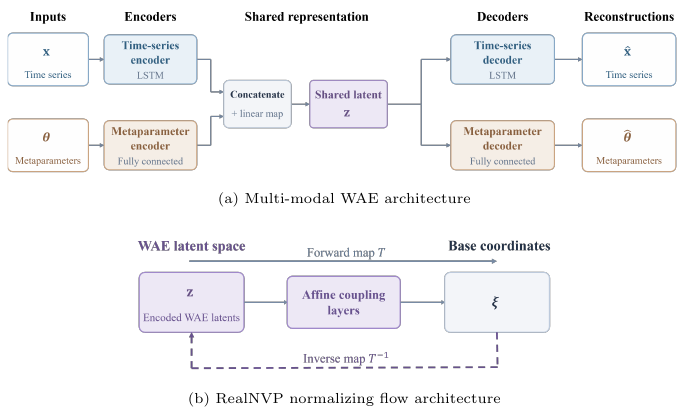}
    \caption{WAE--RealNVP parameterization. (a) The multimodal WAE jointly encodes and reconstructs time series and metaparameters, with latent regularization measured by $\widehat{D}_{\kappa}$. (b) A RealNVP flow is fitted to the encoded latent vectors with the WAE fixed. Its inverse maps standard Gaussian samples to latent vectors for decoding and history matching.}
    \label{fig:wae_flow_schematic}
\end{figure}

To enable efficient data assimilation, we construct the parameterization in Eq.~\ref{eq:dsi_decoder} in two steps. We begin with a multimodal Wasserstein autoencoder (WAE) \citep{tolstikhin2018wasserstein} to learn a shared low-dimensional representation of the response time series and metaparameters. We use a joint encoding (in a shared latent space) because there is an inherent linkage between the statistics of the dynamic responses and the metaparameters. Next, a RealNVP normalizing flow \citep{dinh2017density} transforms this joint representation into a standard Gaussian variable, which serves as the sampling space for the pCN proposals in SMC. The two stages are illustrated in Fig.~\ref{fig:wae_flow_schematic}.

For each realization, we organize the time series into a matrix $\mathbf{x}\in\mathbb{R}^{N_t\times N_c}$, where $N_t$ is the number of selected time steps and $N_c$ is the number of channels. Each channel is standardized using its mean and standard deviation across the training realizations. Next, we collect the $N_\theta=10$ metaparameters into a vector $\boldsymbol{\theta}\in\mathbb{R}^{N_\theta}$. The joint encoder and the two decoder branches define the mappings as follows
\begin{equation}
    \mathbf{z}=f_{\mathrm{enc}}(\mathbf{x},\boldsymbol{\theta}), \qquad \widehat{\mathbf{x}}=f_{\mathrm{dec}}^x(\mathbf{z}), \qquad \widehat{\boldsymbol{\theta}}=f_{\mathrm{dec}}^\theta(\mathbf{z}),
    \label{eq:wae_joint_mapping}
\end{equation}
where $f_{\mathrm{enc}}$ is the encoder, $f_{\mathrm{dec}}^x$ and $f_{\mathrm{dec}}^\theta$ are the time-series and metaparameter decoders, and the hats ($\widehat{\phantom{x}}$) indicate reconstructed quantities. The shared latent vector and the variable $\boldsymbol{\xi}$ both have a dimension of $N_\xi$. In this study we set $N_\xi=64$. The time-series branches use long short-term memory (LSTM) layers to process the time series, while the metaparameter branches use fully connected layers. Features from the two encoder branches are concatenated and then projected into the shared latent space. From this unified representation, the two decoders reconstruct both original inputs. The network architecture is illustrated in Fig.~\ref{fig:wae_flow_schematic}. More details are provided in Supplementary Material (SM).

The WAE objective combines reconstruction errors with latent regularization,
\begin{equation}
    \mathcal{L}_{\mathrm{WAE}}
    = \mathcal{L}_x
    + \lambda_\theta\mathcal{L}_\theta
    + \lambda_\Delta\mathcal{L}_\Delta
    + \lambda_D\widehat{D}_{\kappa}(Q_z,P_0).
    \label{eq:wae_objective}
\end{equation}
Here,  $\mathcal{L}_x$, $\mathcal{L}_\theta$, and
$\mathcal{L}_\Delta$ denote the reconstruction errors for time series, metaparameters, and temporal increments, respectively. The temporal-increment term $\mathcal{L}_\Delta$ penalizes errors in differences between successive time points, encouraging the reconstruction of temporal trends as well as response magnitudes. The time-series losses involve six data types: injection rate, BHP, surface displacement, monitoring pressure, average pressure, and brine flux. Within each type, the mean absolute error is averaged over the corresponding channels and time steps. The coefficients $\lambda_\theta$, $\lambda_\Delta$, and $\lambda_D$ control the relative contributions of the loss terms. In this study, based on some numerical experimentation, we set $\lambda_\theta=0.4$, $\lambda_\Delta=0.1$, and $\lambda_D=30$.

The final term in Eq.~\ref{eq:wae_objective} uses an unbiased estimate $\widehat{D}_{\kappa}$ of the squared maximum mean discrepancy (MMD) \citep{gretton2012kernel} to quantify the divergence between the encoded latent distribution $Q_z$ and the standard Gaussian distribution $P_0=\mathcal{N}(\mathbf{0},\mathbf{I}_{N_\xi})$. This estimate, which is evaluated through a multiscale Gaussian kernel $\kappa$, compares the encoded training samples against independent samples from $P_0$. The detailed loss definitions, weights, and kernel bandwidths are provided in SM.

Although MMD regularization encourages the encoded distribution to align with the standard Gaussian distribution $P_0$, it does not enforce exact Gaussianity. We therefore enhance the trained WAE by fitting a RealNVP flow to its encoded latent vectors. This flow constructs an invertible map $T:\mathbb{R}^{N_\xi}\rightarrow\mathbb{R}^{N_\xi}$, with the base variable $\boldsymbol{\xi}=T(\mathbf{z})$, through a sequence of affine coupling layers. These layers permit the efficient evaluation of both the inverse transformation and the Jacobian determinant. Assuming a standard Gaussian base distribution, the fitted density within the WAE latent space is given by
\begin{equation}
    p_T(\mathbf{z})
    = \varphi_{N_\xi}\!\left[T(\mathbf{z})\right]
      \left|\det\mathbf{J}_T(\mathbf{z})\right|,
    \label{eq:flow_density}
\end{equation}
where $\varphi_{N_\xi}$ is the standard Gaussian density and $\mathbf{J}_T(\mathbf{z})=\partial T(\mathbf{z})/\partial\mathbf{z}$ denotes the flow Jacobian. We train the flow by minimizing the negative log-likelihood
\begin{equation}
    \mathcal{L}_{\mathrm{flow}}
    = -\frac{1}{N_{\mathrm{train}}}
      \sum_{j=1}^{N_{\mathrm{train}}}
      \log p_T\!\left(\mathbf{z}^{(j)}\right),
    \label{eq:flow_training_loss}
\end{equation}
where $N_{\mathrm{train}}$ is the number of training realizations and $\mathbf{z}^{(j)}$ is the latent vector obtained by encoding realization $j$. After training, $\boldsymbol{\xi}$ more closely corresponds to a standard Gaussian distribution than does the WAE latent variable $\mathbf{z}$.

Once the models are trained, prior samples are generated by drawing $\boldsymbol{\xi}\sim P_0$, applying $\mathbf{z}=T^{-1}(\boldsymbol{\xi})$, and decoding,
\begin{equation}
    \widehat{\mathbf{x}}
    = f_{\mathrm{dec}}^x\!\left[T^{-1}(\boldsymbol{\xi})\right],
    \qquad
    \widehat{\boldsymbol{\theta}}
    = f_{\mathrm{dec}}^\theta\!\left[T^{-1}(\boldsymbol{\xi})\right].
    \label{eq:wae_flow_generation}
\end{equation}
The detailed network configurations, including the layer dimensions, along with the WAE and RealNVP training settings, are provided in SM. During history matching, the SMC algorithm updates $\boldsymbol{\xi}$ using pCN proposals. Each proposal is inverse-transformed and decoded to evaluate its likelihood against the observational data. The final weighted particles are decoded to obtain posterior samples of the time series and metaparameters.

\subsection{Summary of overall DSI workflow}
\label{subsec:dsi_summary}

\begin{figure}[h!]
    \centering
    \includegraphics[width=\textwidth]{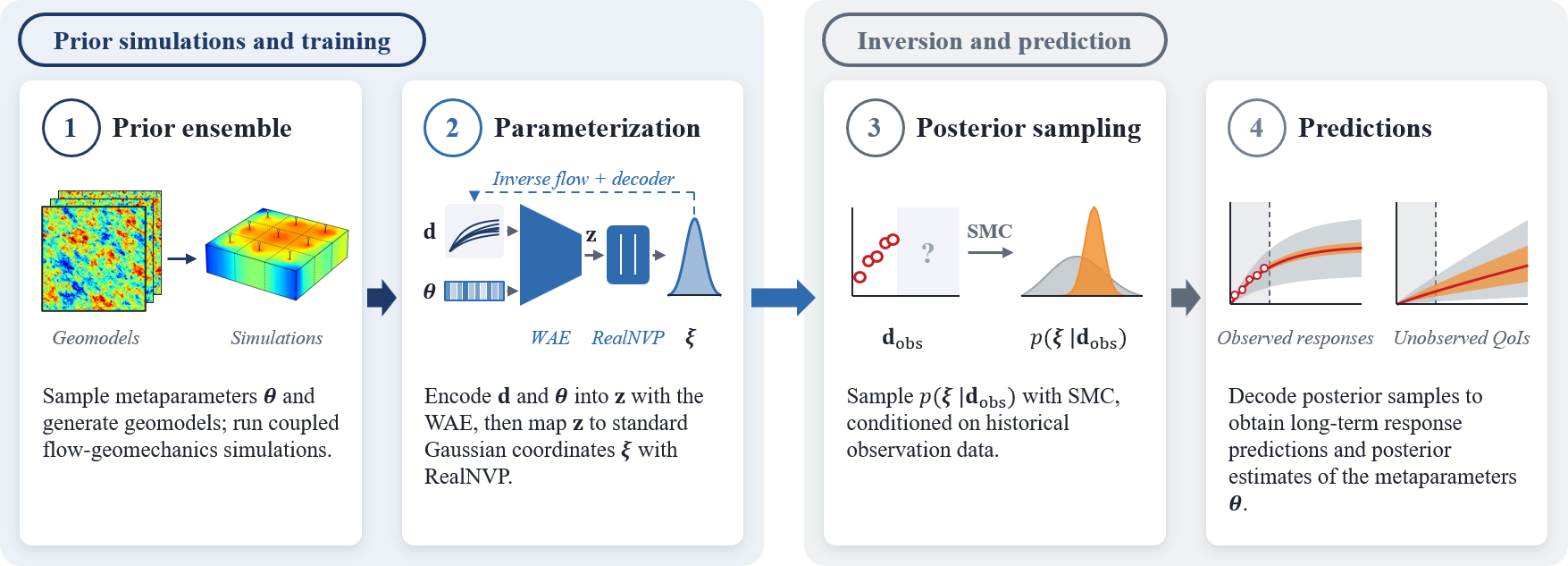}
    \caption{DSI workflow for basin-scale CO$_2$ storage. Step~1 shows prior log-permeability realizations and  simulation results at year~50 for one realization. Inverted triangles and dashed lines indicate injectors and project boundaries. Step~2 illustrates the data parameterization procedure. In Steps~3 and~4, open red circles represent observations, and gray and orange regions denote prior and posterior results. In Step~4, solid red lines indicate the true responses, and vertical dashed lines mark the end of the history-matching period.}
    \label{fig:workflow}
\end{figure}

We now summarize the workflow for DSI-based data assimilation. The overall procedure is illustrated in Fig.~\ref{fig:workflow}. We first generate 5000 geomodels by randomly sampling the 10 metaparameters from the uniform priors listed in Table~\ref{Table: params} and then applying SGeMS to construct the log-permeability field. The porosity distribution is determined from $\log k$ and metaparameters $d$ and $e$. Coupled flow-geomechanics simulations are then performed in tNavigator. These runs each take about 30~minutes on an AMD EPYC-7543 CPU with up to 50 jobs running in parallel. From each run, we record 72 response quantities across nine time steps (2, 4, 6, 8, 10, 20, 30, 40, and 50~years). These quantities include nine injection rates, nine BHPs, 21~surface displacements, 12~monitoring pressures, 12~interproject (cumulative) brine fluxes, and nine project-average pressures. Each data vector $\mathbf{d}_i$, which comprises a concatenation of these simulation results for a particular realization ($i=1,\ldots,5000$), is thus of dimension $72\times9=648$. 

The full dataset is split into 3500 training, 500 validation, and 1000 test samples. We train the WAE to encode the responses and metaparameters into a 64-dimensional latent space, followed by the RealNVP flow that maps these latent vectors to a standard Gaussian distribution. The data parameterization thus provides both dimension reduction (of about a factor of 10, from 658 to 64) and a Gaussian representation in place of the very general non-Gaussian distribution associated with the 72~sets of time-series data and 10~metaparameters. On an Nvidia V100 GPU, training the WAE and RealNVP takes about 13~minutes and 2~minutes, respectively. For the data-space inversion step, SMC uses 2000 particles, initialized from the standard Gaussian distribution, $\boldsymbol{\xi} \sim \mathcal{N}(\mathbf{0},\mathbf{I}_{64})$. Posterior samples, conditioned on the observations, are then generated using the DSI framework. Because no additional simulations are required at this stage, DSI executes very quickly, with each run requiring less than 10~seconds on the Nvidia V100 GPU. This inversion speed represents a major advantage for DSI. The bulk of the computational effort in the overall workflow is in the simulation of the 5000 prior models.

\section{Basin-scale data assimilation results}
\label{sec:results}
In this section, we first evaluate the data parameterization. We then present DSI results for two synthetic true models. In Case~1 (involving true model~1), we provide results for the system responses, while in Case~2, we show results for key QoIs along with pressure-attribution effects. We also demonstrate the superiority of DSI relative to the direct use of prior simulation results from a few ``nearby'' models.

\subsection{Assessment of data parameterization}

\begin{figure}[h!]
    \centering
    \includegraphics[width=\textwidth]{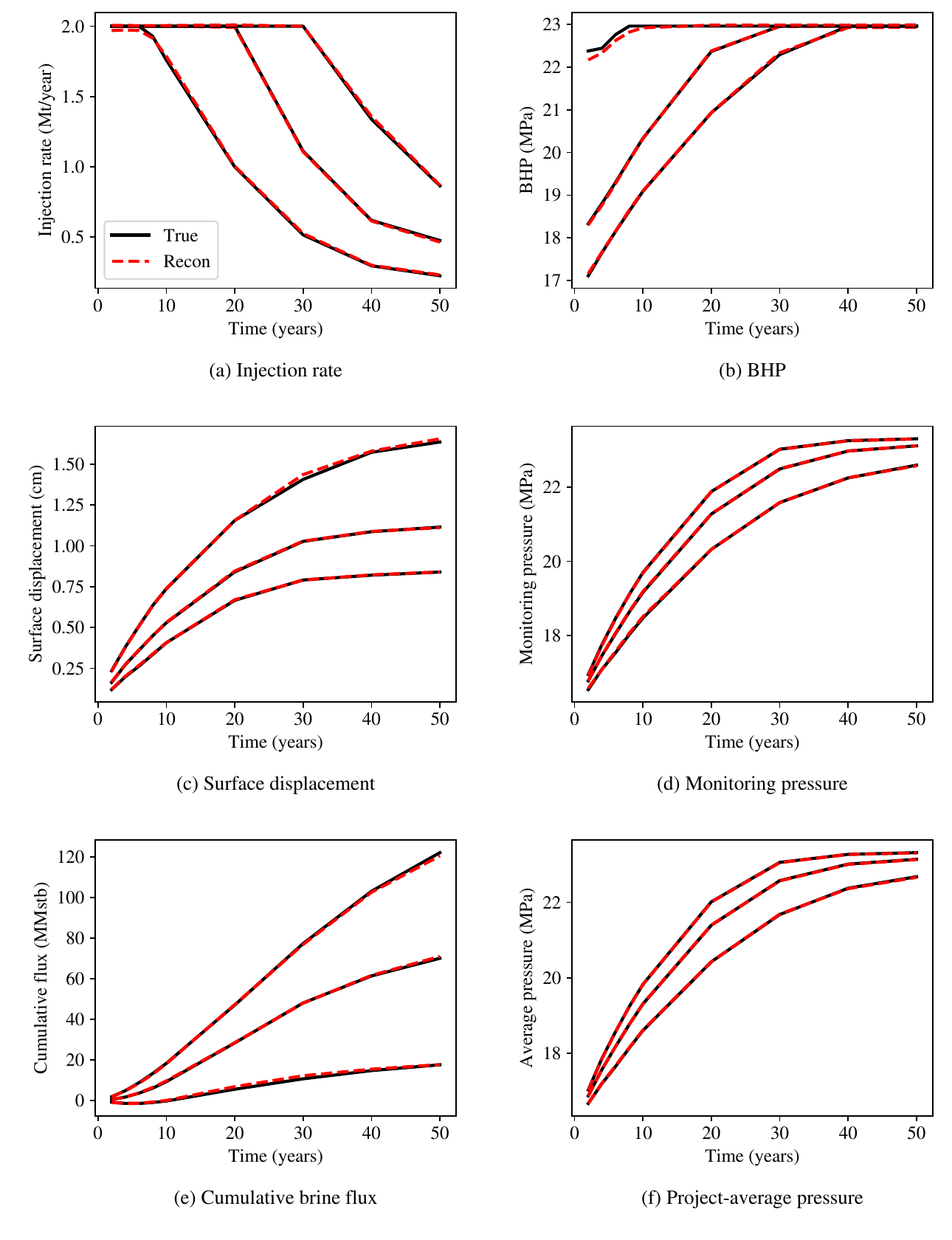}
    \caption{WAE reconstruction results for selected data variables in the test set: (a) injection rate at Injector~5, (b) BHP at Injector~5, (c) surface displacement at Location~3, (d) monitoring pressure at Monitor~3, (e) cumulative brine flux from Project~5 to Project~4, and (f) project-average pressure for Project~5. Solid black curves represent the $\mathrm{P}_{10}$, $\mathrm{P}_{50}$, and $\mathrm{P}_{90}$ percentiles of the simulation results from the test set, and dashed red curves denote the corresponding WAE reconstructions.}
    \label{fig:reconstruction}
\end{figure}

\begin{figure}[h!]
    \centering
    \includegraphics[width=\textwidth]{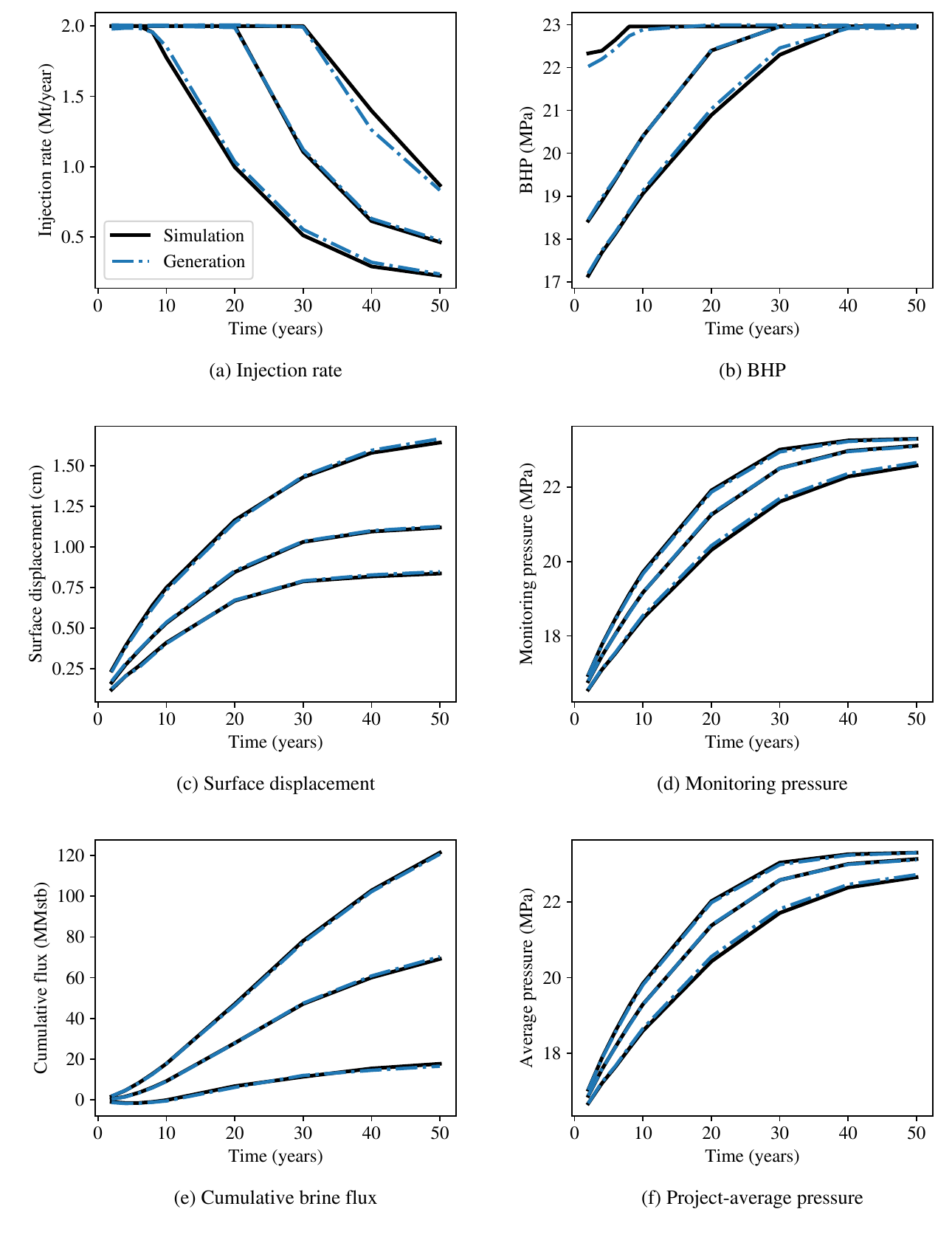}
    \caption{WAE--RealNVP generation results for selected data variables: (a) injection rate at Injector~5, (b) BHP at Injector~5, (c) surface displacement at Location~3, (d) monitoring pressure at Monitor~3, (e) cumulative brine flux from Project~5 to Project~4, and (f) project-average pressure for Project~5. Solid black curves represent the $\mathrm{P}_{10}$, $\mathrm{P}_{50}$, and $\mathrm{P}_{90}$ percentiles of the simulation results from the test set, and dash-dotted blue curves denote the corresponding values for the generated responses.}
    \label{fig:generation}
\end{figure}

We first assess the reconstruction accuracy of the WAE.
In this assessment we input each test-set $\mathbf{d}_i$ and the corresponding metaparameters $\boldsymbol{\theta}_i$ ($i=1,\ldots,1000$), in turn into the encoder portion of the WAE to construct a $\mathbf{z}_i$ vector. 
This $\mathbf{z}_i$ is then passed through the decoder portion. 
The RealNVP flow network is not needed in this reconstruction assessment. This is because the forward transformation $\boldsymbol{\xi}_i = T(\mathbf{z}_i)$ followed by its inverse $\mathbf{z}_i = T^{-1}(\boldsymbol{\xi}_i)$ between the encoder and decoder exactly recovers the original encoded latent vector $\mathbf{z}_i$, thus yielding the same reconstruction.

In Fig.~\ref{fig:reconstruction} we compare the $\mathrm{P}_{10}$, $\mathrm{P}_{50}$, and $\mathrm{P}_{90}$ (10th, 50th and 90th percentile) test-set simulation results (solid black curves) to the WAE reconstructions (dashed red curves). Results are shown for the six quantities (injection rate, BHP, surface displacement, monitoring pressure, cumulative brine flux, and project-average pressure) at the selected locations highlighted in Fig.~\ref{fig:location}. Across the 50-year period, the reconstructed curves align closely with the simulation results. The model accurately captures both the initial plateau and subsequent decline in injection rate, as well as the BHP buildup toward the prescribed limit. The temporal evolution of surface displacement and monitoring pressure is also well preserved. Importantly, we observe excellent agreement for cumulative brine flux and project-average pressure, which are two of the primary QoIs in this study. Although slight deviations appear in the early-time BHP and the $\mathrm{P}_{90}$ surface displacement response, the overall reconstruction quality of these time series is excellent.

To evaluate the generative performance of the data parameterization, we draw 5000 (new) random samples of the latent variable $\boldsymbol{\xi}$ from the 64-dimensional standard Gaussian distribution. These samples are passed through the inverse RealNVP flow and the WAE decoder to generate new responses. Fig.~\ref{fig:generation} compares the $\mathrm{P}_{10}$, $\mathrm{P}_{50}$, and $\mathrm{P}_{90}$ profiles of the test-set simulation results (solid black curves) and the generated responses (dash-dotted blue curves). Results are presented for the same six quantities and locations used in the reconstruction evaluation. In contrast to the reconstruction assessment (Fig.~\ref{fig:reconstruction}), we no longer have a one-to-one correspondence between the models used for the two sets of results. Nonetheless, the statistics of the generated responses closely match those of the reference simulations. Some minor discrepancies are evident in the injection rate and BHP responses. These differences are likely due to the inherent difficulty of capturing the abrupt changes imposed by the maximum BHP limit. 

Additional reconstruction and generation results are shown in Figs.~S1 and~S2 in SM. These results, along with those in Figs.~\ref{fig:reconstruction} and~\ref{fig:generation}, demonstrate that our data parameterization is indeed able to represent the data variables, over the appropriate range, that appear in our DSI formulation.

\subsection{DSI results for Case~1} 

\begin{figure}[h!]
    \centering
    \includegraphics[width=\textwidth]{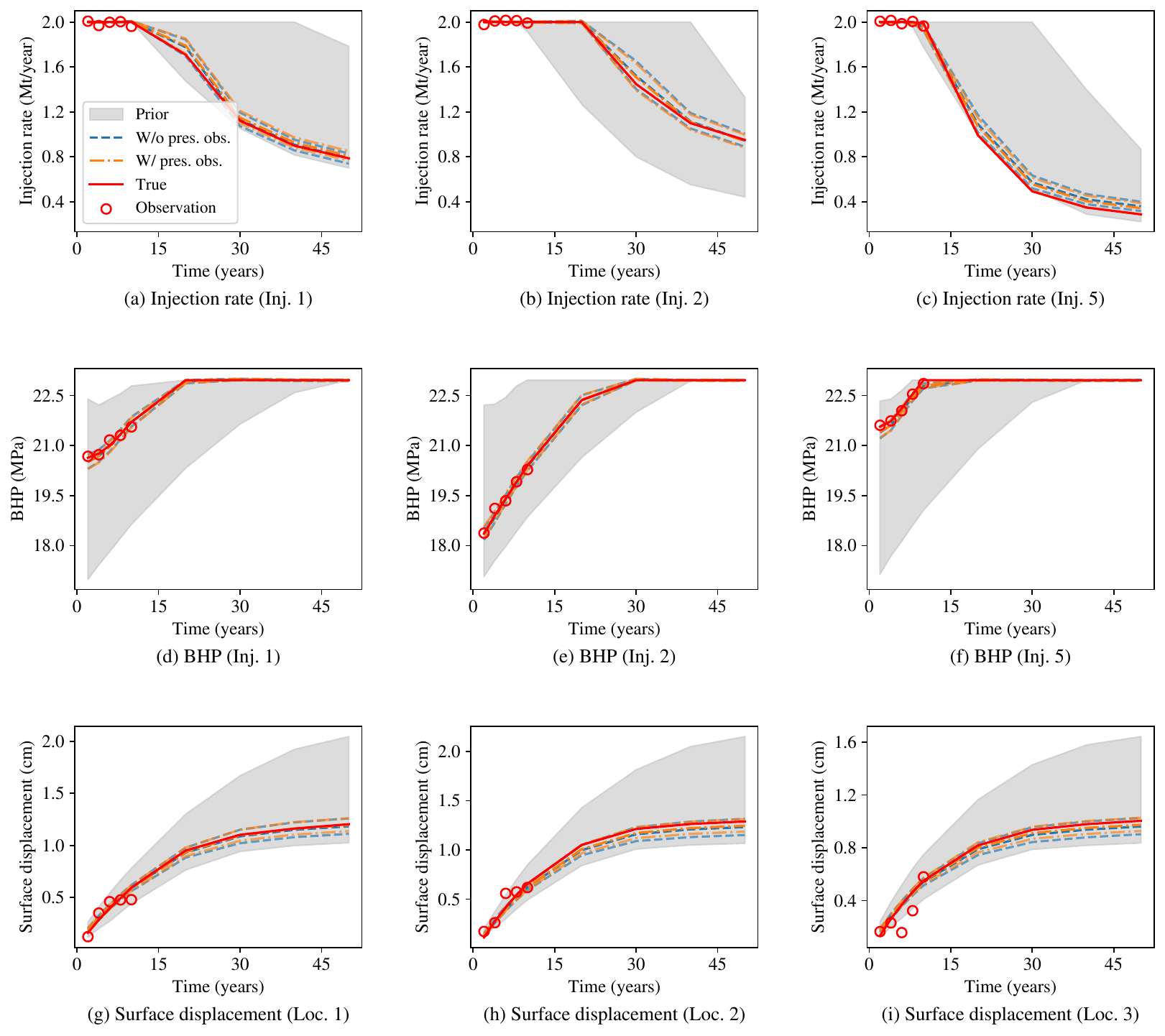}
    \caption{Prior and posterior predictions for Case~1: (a--c) injection rate and (d--f) BHP at Injectors~1, 2, and~5; and (g--i) surface displacement at Locations~1--3 (shown in Fig.~\ref{fig:location}). Gray shaded regions indicate the prior $\mathrm{P}_{10}$--$\mathrm{P}_{90}$ ranges. Dashed blue and dash-dotted orange curves show the posterior $\mathrm{P}_{10}$, $\mathrm{P}_{50}$, and $\mathrm{P}_{90}$ predictions obtained without and with monitoring-pressure observations, respectively. Solid red curves denote the true responses, and open red circles represent the synthetic observations collected during the first 10~years.}
    \label{fig:posterior_wgir_bhp_disp}
\end{figure}

\begin{figure}[h!]
    \centering
    \includegraphics[width=\textwidth]{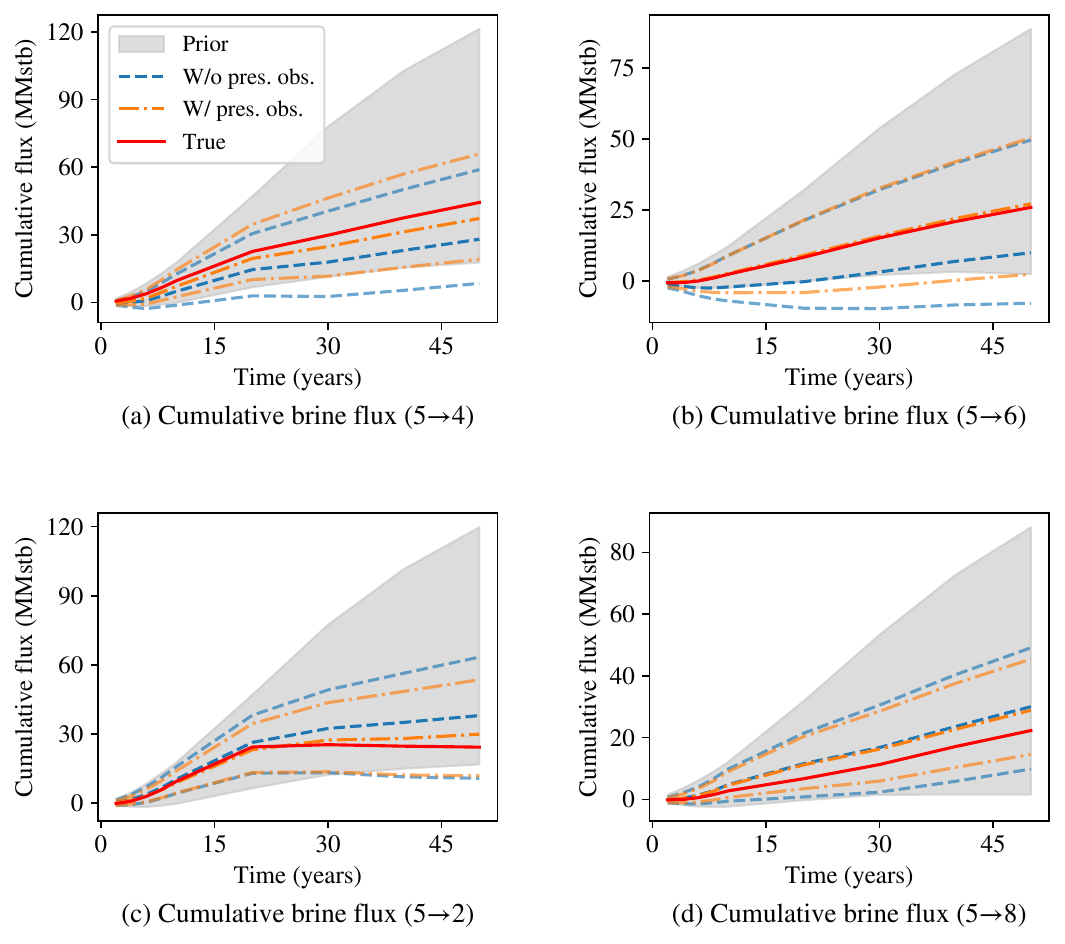}
    \caption{Prior and posterior predictions of cumulative brine flux for Case~1: (a--d) fluxes from Project~5 to Projects~4, 6, 2, and~8. Positive values denote net brine migration from Project~5 into the neighboring project, while negative values denote net migration into Project~5. Gray shaded regions indicate the prior $\mathrm{P}_{10}$--$\mathrm{P}_{90}$ ranges. Dashed blue and dash-dotted orange curves show the posterior $\mathrm{P}_{10}$, $\mathrm{P}_{50}$, and $\mathrm{P}_{90}$ predictions obtained without and with monitoring-pressure observations, respectively. Solid red curves denote the true responses.}
    \label{fig:posterior_brine_flux}
\end{figure}

\begin{figure}[h!]
    \centering
    \includegraphics[width=\textwidth]{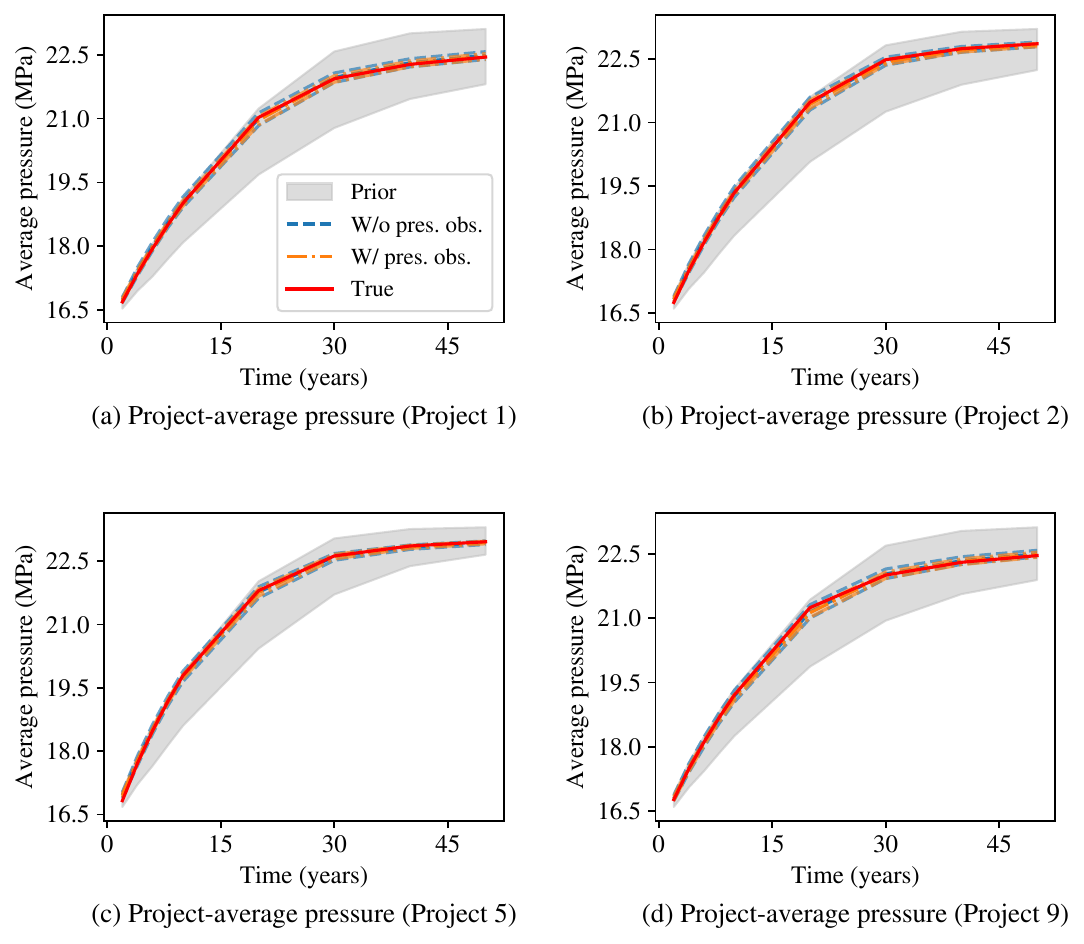}
    \caption{Prior and posterior predictions of project-average pressure for Case~1: (a--d) Projects~1, 2, 5, and~9. Gray shaded regions indicate the prior $\mathrm{P}_{10}$--$\mathrm{P}_{90}$ ranges. Dashed blue and dash-dotted orange curves show the posterior $\mathrm{P}_{10}$, $\mathrm{P}_{50}$, and $\mathrm{P}_{90}$ predictions obtained without and with monitoring-pressure observations, respectively. Solid red curves denote the true responses.}
    \label{fig:posterior_average_pressure}
\end{figure}

\begin{figure}[h!]
    \centering
    \includegraphics[width=\textwidth]{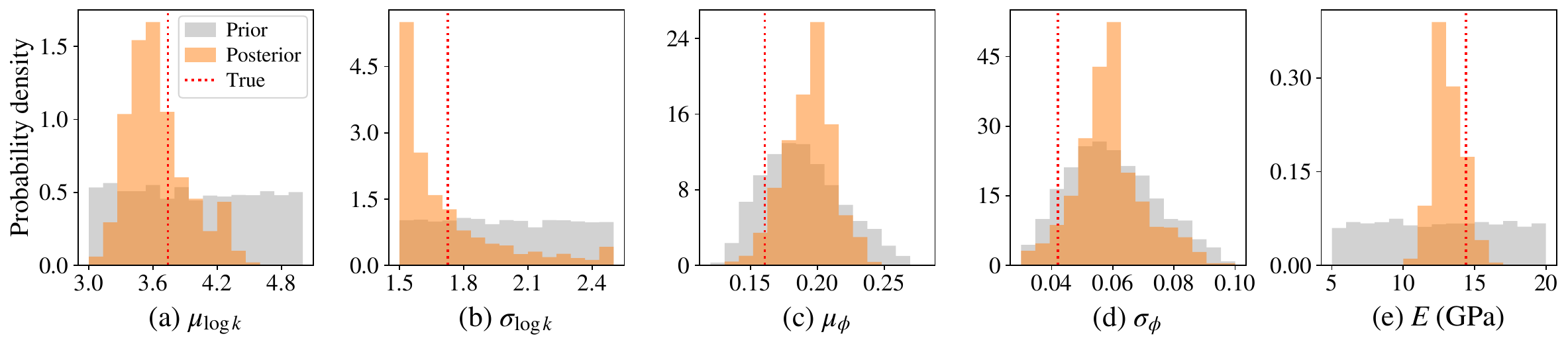}
    \caption{Prior and posterior marginal distributions of the metaparameters for Case~1: (a) mean log-permeability $\mu_{\log k}$, (b) standard deviation of log-permeability $\sigma_{\log k}$, (c) mean porosity $\mu_{\phi}$, (d) standard deviation of porosity $\sigma_{\phi}$, and (e) Young's modulus $E$. Gray and orange histograms represent the prior and posterior (with Set~2 observations) distributions. Dotted red vertical lines denote the true values.}
    \label{fig:posterior_metaparameters}
\end{figure}

We now apply the DSI framework for two distinct true models. Observations are collected during the first 10~years, and these are used to provide predictions for the full set of quantities (some of which are displayed in Figs.~\ref{fig:reconstruction} and~\ref{fig:generation}) over the 50-year injection period. Two different sets of observations collected in the first 10~years are considered. Set~1 uses only readily available measurements that would entail essentially no additional cost (in practice) to collect. These include injection-rate and BHP data for each well and InSAR surface displacement data. Set~2 observations additionally include in-situ monitoring-well pressure data. These measurements will introduce additional cost because they require monitoring wells to be drilled and instrumented. Our DSI results will allow us to quickly evaluate the impact of these in-situ measurements on predictions.

We first show predictions (out to 50~years) for quantities that can be observed directly over the first 10~years of injection. Fig.~\ref{fig:posterior_wgir_bhp_disp} displays the injection rate and BHP for Injectors~1, 2, and~5, and surface displacement at Locations~1, 2, and~3 (shown in Fig.~\ref{fig:location}). Here, the gray shaded region represents the prior $\mathrm{P}_{10}$--$\mathrm{P}_{90}$ range, the dashed blue  curves show the posterior $\mathrm{P}_{10}$, $\mathrm{P}_{50}$, and $\mathrm{P}_{90}$ predictions obtained with Set~1 data (i.e., without monitoring-pressure observations), and the dash-dotted orange lines show analogous posterior results with Set~2 data. The solid red curves denote the true responses over the 50-year period, and the open red circles show the synthetic observations collected during the first 10~years (these deviate from the red curves due to added noise).

Both sets of observations lead to substantial uncertainty reduction in these quantities. The posterior predictions capture the main trends during both the history-matching and prediction periods. This includes the BHP buildup and the time at which the BHP limit is reached, the resulting drop in injection rate, and the gradual increase in surface displacement. Overall, the two sets of observations lead to very similar posterior predictions for all three quantities, though slight improvements with the Set~2 observations are evident in some cases. For example, in Fig.~\ref{fig:posterior_wgir_bhp_disp}(c), the true response after year~20 falls slightly below the posterior $\mathrm{P}_{10}$ obtained without monitoring-pressure data, while it largely stays within the $\mathrm{P}_{10}$--$\mathrm{P}_{90}$ range when these observations are included. The posterior ranges for surface displacement also become slightly narrower with the Set~2 observations. 

We next consider two project-level QoIs -- brine flux and project-average pressure. Because these spatially integrated quantities cannot be measured directly, they are inferred from the available observations through DSI. 
Fig.~\ref{fig:posterior_brine_flux} presents the cumulative brine fluxes between Project~5 and its four neighboring projects (curves and shading in this figure are as described previously). Positive brine-flux values indicate net brine migration out of Project~5, and negative values indicate net flow into Project~5. For all four interproject brine fluxes, both observation sets provide uncertainty reduction relative to the prior. Less uncertainty reduction is achieved here, however, than for the directly observed quantities shown in Fig.~\ref{fig:posterior_wgir_bhp_disp}. Comparing the orange curves to the blue curves in Fig.~\ref{fig:posterior_brine_flux}, we also see that the inclusion of the monitoring-pressure data leads to more overall uncertainty reduction (narrower $\mathrm{P}_{10}$--$\mathrm{P}_{90}$ ranges) for the brine fluxes. These results illustrate that the observed data, although indirect, enable a degree of uncertainty reduction in integrated project-scale QoIs. The posterior brine fluxes still show a moderate level of uncertainty, however.

The project-average pressure predictions for Projects~1, 2, 5, and~9 are shown in Fig.~\ref{fig:posterior_average_pressure}. For all four projects, both observation sets substantially reduce the uncertainty compared to the prior and capture the true pressure buildup over the 50-year period. There is not much benefit from the monitoring-pressure data here because the predictions with Set~1 measurements are already quite accurate.

Because the responses and metaparameters are jointly parameterized through the multimodal WAE, posterior metaparameter samples can be obtained directly from the same latent vectors used for the response predictions. Fig.~\ref{fig:posterior_metaparameters} compares the prior and posterior marginal distributions for five of the metaparameters. The gray histograms show the prior distributions, the orange histograms denote the posterior distributions obtained with the Set~2 observations, and the dotted red vertical lines indicate the true values. Varying degrees of uncertainty reduction are achieved for these metaparameters. In all cases the posterior mode lies relatively near the true value. For the five remaining metaparameters (correlation lengths in the $x$, $y$, and $z$ directions, azimuth, and dip angle), which are not shown, there is very little difference between the priors and posteriors, indicating that the measurements are not informative for these quantities.

\subsection{DSI and pressure attribution results for Case~2}

\begin{figure}[h!]
    \centering
    \includegraphics[width=\textwidth]{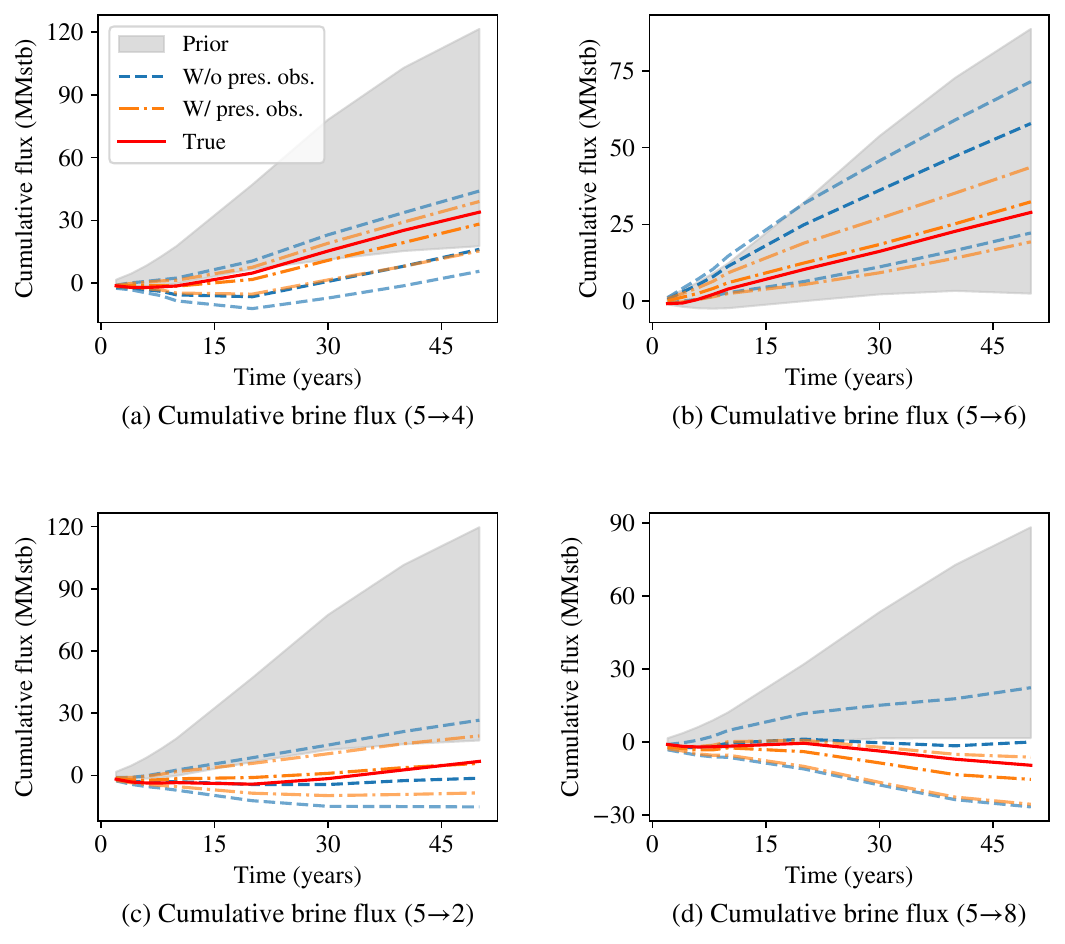}
    \caption{Prior and posterior predictions of cumulative brine flux for Case~2: (a--d) fluxes from Project~5 to Projects~4, 6, 2, and~8. Negative values denote net brine migration from the neighboring project into Project~5. Gray shaded regions indicate the prior $\mathrm{P}_{10}$--$\mathrm{P}_{90}$ ranges. Dashed blue and dash-dotted orange curves show the posterior $\mathrm{P}_{10}$, $\mathrm{P}_{50}$, and $\mathrm{P}_{90}$ predictions obtained without and with monitoring-pressure observations, respectively. Solid red curves denote the true responses.}
    \label{fig:posterior_brine_flux_true2}
\end{figure}

\begin{figure}[h!]
    \centering
    \includegraphics[width=\textwidth]{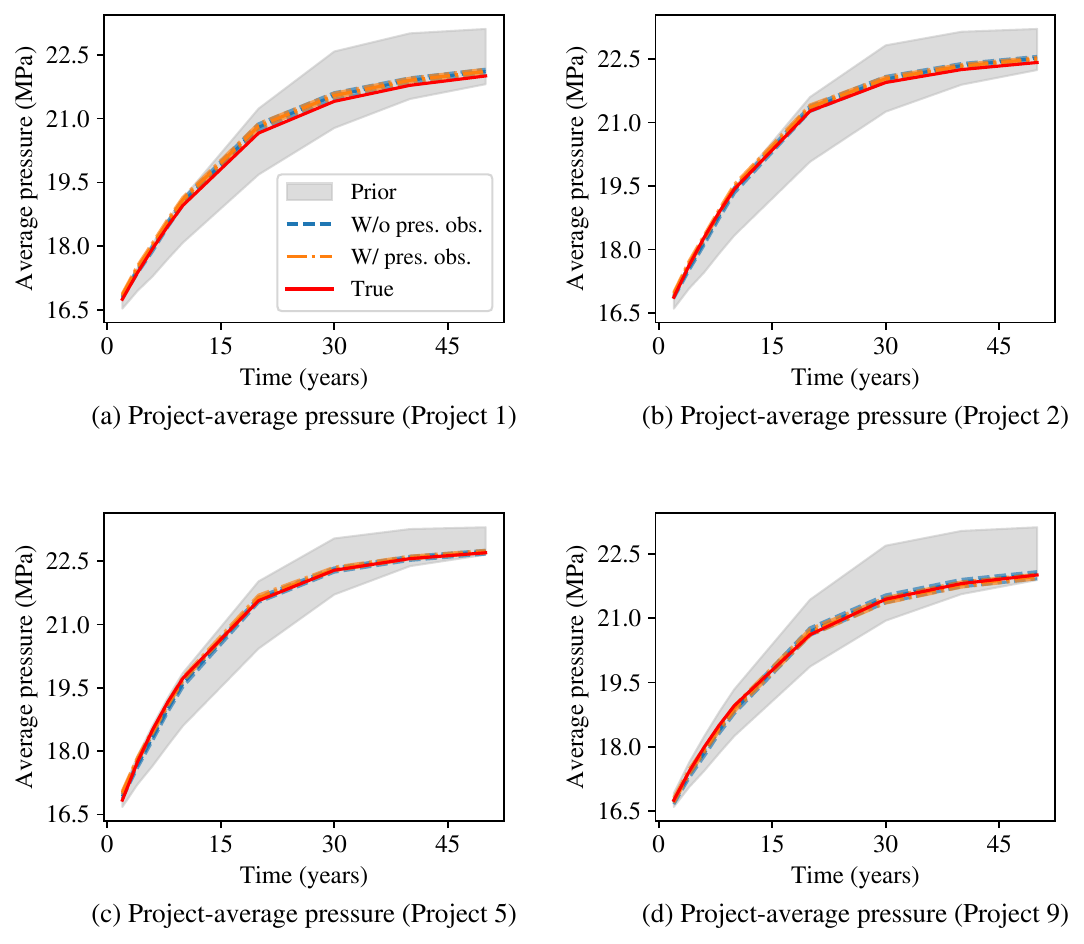}
    \caption{Prior and posterior predictions of project-average pressure for Case~2: (a--d) Projects~1, 2, 5, and~9. Gray shaded regions indicate the prior $\mathrm{P}_{10}$--$\mathrm{P}_{90}$ ranges. Dashed blue and dash-dotted orange curves show the posterior $\mathrm{P}_{10}$, $\mathrm{P}_{50}$, and $\mathrm{P}_{90}$ predictions obtained without and with monitoring-pressure observations, respectively. Solid red curves denote the true responses.}
    \label{fig:posterior_average_pressure_true2}
\end{figure}

\begin{figure}[h!]
    \centering
    \includegraphics[width=\textwidth]{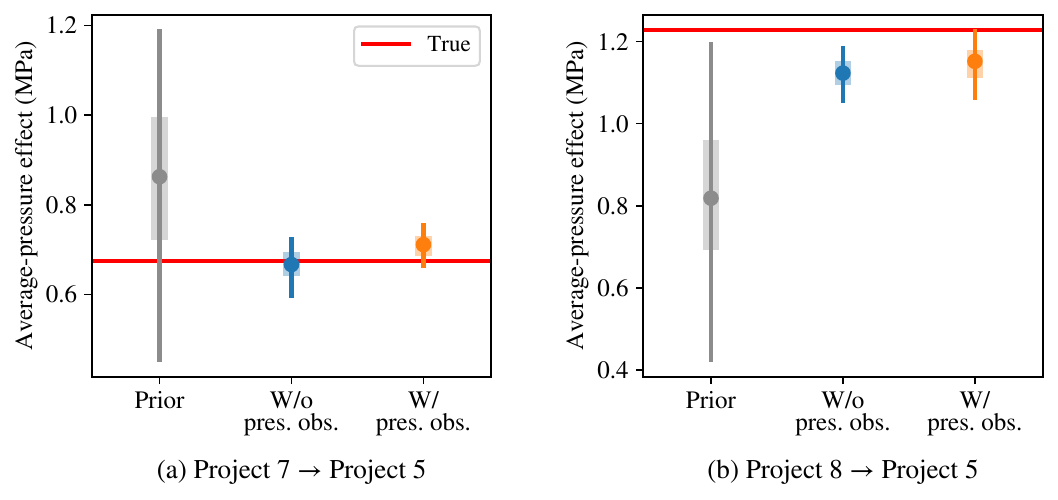}
    \caption{Estimated effects of (a) Project~7 and (b) Project~8 on the project-average pressure in Project~5 for Case~2. Gray symbols represent the neural-network predictions from the prior samples, while blue and orange symbols show neural-network predictions based on posterior samples obtained without and with monitoring-pressure observations. Thin vertical lines and thick shaded bars indicate the $\mathrm{P}_{5}$--$\mathrm{P}_{95}$ and $\mathrm{P}_{25}$--$\mathrm{P}_{75}$ ranges, with circles denoting the median ($\mathrm{P}_{50}$) values. Solid red horizontal lines represent the true values obtained from single-project simulations for true model~2.}
    \label{fig:posterior_pressure_attribution}
\end{figure}

\begin{figure}[tbp]
    \centering
    \includegraphics[width=\textwidth]{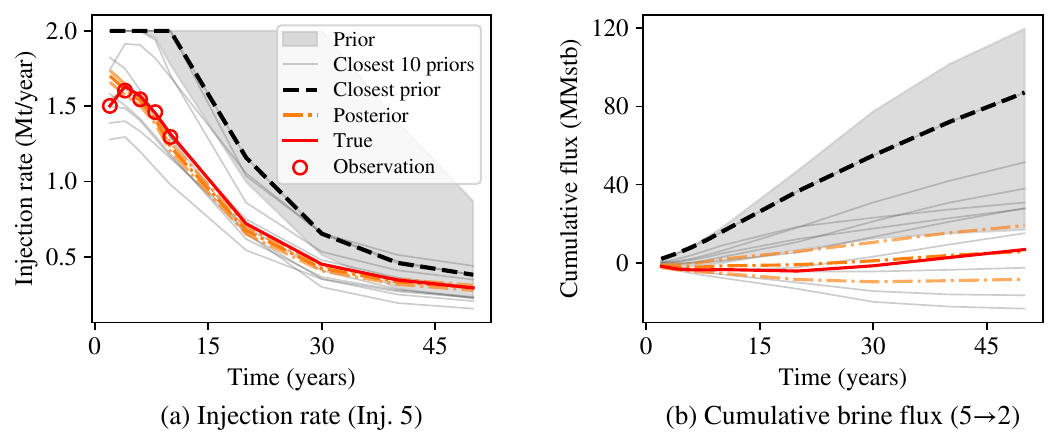}
    \caption{Comparison of responses from the closest prior realizations with DSI posterior predictions for Case~2: (a) injection rate for Injector~5 and (b) cumulative brine flux from Project~5 to Project~2. Gray shaded regions indicate the prior $\mathrm{P}_{10}$--$\mathrm{P}_{90}$ ranges. Thin gray curves represent results for the ten closest prior realizations, and the dashed black curves show results for the realization closest (in an overall sense) to $\mathbf{d}_{\mathrm{obs}}$. Dash-dotted orange curves show the posterior $\mathrm{P}_{10}$, $\mathrm{P}_{50}$, and $\mathrm{P}_{90}$ DSI predictions (with monitoring-pressure observations). Solid red curves denote the true responses, and open red circles represent the synthetic observations.}
    \label{fig:closest_prior_true2}
\end{figure}

True model~2 (considered in Case~2) differs from true model~1 in that it exhibits more extreme interproject brine flux dynamics. Although all true fluxes in Case~1 fall within the prior $\mathrm{P}_{10}$--$\mathrm{P}_{90}$ ranges, Case~2 involves responses that drop below the $\mathrm{P}_{10}$ level.
The inversion procedure is the same as for Case~1, and we again consider two observation setups (Sets~1 and~2). 
The posterior predictions for injection rates, BHPs, and surface displacements achieve an accuracy comparable to that of Case~1 (Fig.~\ref{fig:posterior_wgir_bhp_disp}). These results are shown in SM (Fig.~S3).

Here, for brevity, we present dynamic posterior results only for brine flux and project-average pressure.
In Fig.~\ref{fig:posterior_brine_flux_true2}, we show the cumulative brine fluxes between Project~5 and Projects~4, 6, 2, and~8, following the same sign, shading, and line conventions as before. The use of observation Set~1 is somewhat effective in reducing uncertainty, though a high level of posterior uncertainty remains for flux from Project~5 to Project~6. The use of observation Set~2 is very effective here, and the narrower posterior ranges in this case relative to those for Set~1 are clearly evident. Notably, for the fluxes between Project~5 and Projects~2 and~8 (Figs.~\ref{fig:posterior_brine_flux_true2}c and~d), the true responses, although still within the full prior, lie below the prior $\mathrm{P}_{10}$ curves. Conditioning on either Set~1 or Set~2 data successfully shifts the posterior predictions downward to capture these extreme responses, though higher accuracy is achieved with Set~2. 
Note also that, unlike in Case~1, brine flows from Project~8 into Project~5, while it initially flows from Project~2 into Project~5 before reversing direction. 
This demonstrates that interactions between projects can be quite variable, and that our framework is able to provide useful predictions for these complex effects.

The project-average pressure predictions for Projects~1, 2, 5, and~9, shown in Fig.~\ref{fig:posterior_average_pressure_true2}, are again very accurate. This is consistent with the results for Case~1 (Fig.~\ref{fig:posterior_average_pressure}). Both observation sets capture the overall pressure buildup and substantially reduce uncertainty compared to the prior. Adding the monitoring-pressure data further improves the predictions, though the effect is small since the Set~1 results already have very narrow ranges. 

The posterior marginal distributions (using Set~2 observations) for the same five metaparameters shown for Case~1 are displayed in Fig.~S4 in SM. We again observe varying degrees of uncertainty reduction, with clear impact for $\mu_{\log k}$ and $E$, consistent with our observations for Case~1.

There are many ways of quantifying the interactions between projects, and different metrics may be used in different jurisdictions. Brine fluxes, as shown in Figs.~\ref{fig:posterior_brine_flux} and~\ref{fig:posterior_brine_flux_true2}, are one such quantity, since these represent an actual ``trespass'' from one project/lease to another. Another metric of interest is ``pressure trespass,'' which we now consider. Pressure trespass is defined here as the impact of one project on the average pressure of another project. This can be computed using various approximations. In this study we treat this in terms of superposition problems, as we now describe.

For a particular geomodel realization, we have a set of injection rates for each of the nine wells in the basin. Wells switch from rate to BHP control when they reach their BHP limit. For a given geomodel, we now perform nine separate runs, with only one well active in each run. In the first run Injector~1 is active, in the second run Injector~2 is active, etc. The injection schedule for the active well is prescribed to be precisely its injection schedule in the basin-scale (nine-well) model. From each of these simulations, we then compute the impact of Project~$j$ on the average pressure of Project~$i$. The specific quantity we consider here is the pressure contribution of each project to the pressure buildup within the Project~5 lease area at year~50. 
To avoid running nine extra simulations for all 5000 realizations, we perform these runs for a subset of 500 realizations randomly selected from the full set (this entails performing 4500 additional simulations). 
Due to nonlinearity effects, the sum of the nine single-well solutions does not give the exact pressure field from the basin-scale simulation, but the approximation it provides is sufficiently accurate for this assessment.

We then use these data to train a fully connected neural network that maps the full response vector at year~50 to the eight pressure contributions from the projects surrounding Project~5. We apply this trained network to the DSI posterior predictions to estimate the pressure contribution from each project at year~50. Note that, if higher-order pressure effects between projects (i.e., beyond first-order superposition) were computed in the simulation step, we could train the fully connected neural network to predict these quantities from DSI results.

Fig.~\ref{fig:posterior_pressure_attribution} shows the estimates for pressure interference from Projects~7 and~8 on Project~5. Projects~7 and~8 provide the smallest and largest pressure contributions, respectively, to Project~5 (in Case~2). The gray symbols represent the network predictions for the prior samples, and the blue and orange symbols show the predictions for the posterior samples obtained without (Set~1) and with (Set~2) the monitoring-pressure data. The thin vertical lines show the $\mathrm{P}_{5}$--$\mathrm{P}_{95}$ ranges, the thick bars denote the $\mathrm{P}_{25}$--$\mathrm{P}_{75}$ ranges, and the circles indicate the $\mathrm{P}_{50}$ result. We show $\mathrm{P}_{5}$--$\mathrm{P}_{95}$ ranges here to emphasize the level of uncertainty reduction achieved. The red horizontal lines show the true pressure contributions, obtained from single-well simulations with true model~2.

We see in Fig.~\ref{fig:posterior_pressure_attribution} that the prior distributions for the effects of Projects~7 and~8 on Project~5 are very similar, with 90\% of the responses in both cases spanning from about 0.4~MPa to 1.2~MPa. By contrast, the pressure contributions estimated from the DSI posterior samples show much narrower uncertainty ranges and clear differences between the effects of the two projects. Importantly, these shifts move the posterior predictions to be close to the true result. The use of Set~2 observations leads to slight improvements in accuracy. For the pressure contribution of Project~8 to Project~5, adding the monitoring-pressure observations shifts the $\mathrm{P}_{5}$--$\mathrm{P}_{95}$ range such that the true result is captured.

Our final set of results demonstrates the benefit of applying DSI compared to simply finding the ``closest'' prior simulation results and using them for predictions. For this comparison, we define ``closeness'' in terms of an appropriate weighted mismatch. For realization $i$, $i=1, \ldots, 3500$ in the prior ensemble, this mismatch is defined as  
$\left(\mathbf{d}^h_i-\mathbf{d}_{\mathrm{obs}}\right)^{\mathrm{T}}\mathbf{C}_{\mathrm{D}}^{-1}\left(\mathbf{d}^h_i-\mathbf{d}_{\mathrm{obs}}\right)$, where $\mathbf{d}^h_i$ denotes the simulated historical data for realization $i$, and $\mathbf{d}_{\mathrm{obs}}$ contains the corresponding observations for the true case considered. Note that this determination entails the consideration of all historical data together, not just data of a particular type or at a specific location. The models with the 10 smallest mismatches are shown in the results we now present.

Figs.~\ref{fig:closest_prior_true2}a and~b show the injection rate at Injector~5 and the cumulative brine flux from Project~5 to Project~2. The thin gray curves show results for the 10 closest prior realizations, the dashed black curve indicates the single closest realization, and the orange curves show the DSI $\mathrm{P}_{10}$--$\mathrm{P}_{50}$--$\mathrm{P}_{90}$ posterior results. For both quantities, the 10 selected prior realizations span a much wider range than the DSI posterior uncertainty range, and the single closest realization is actually quite far from the true curves in Fig.~\ref{fig:closest_prior_true2}. Recall that this model is identified by considering all components of $\mathbf{d}_{\mathrm{obs}}$ (which include all injection rates, BHPs,
surface displacements, and monitoring pressures), not just those corresponding to the data in Fig.~\ref{fig:closest_prior_true2}a and~b. These results demonstrate that simply selecting the closest prior models does not lead to reliable predictions or appropriate uncertainty ranges for individual QoIs. By contrast, DSI posterior samples track the true injection rate and cumulative brine flux much more closely. The DSI procedure is superior to this simpler approach because it introduces an appropriate parameterization that can be sampled efficiently, and it is constructed to provide realistic time series for all components in the full $\mathbf{d}$ vector.

\section{Concluding remarks}
\label{sec:conclusions}

In this study, we introduced a workflow based on data space inversion to predict key quantities and interactions for multiple CO$_2$ storage projects operating within the same basin. The model considered involved nine projects in a regular arrangement, with properties informed by the Mt.~Simon formation. We predicted the time-evolution of quantities that can be observed at early stages of the project (such as well injection rates and BHPs), along with project-level quantities that cannot be directly measured. The latter include brine flux (or trespass) between projects and project-average pressure buildup. 

The DSI workflow entails simulating a large number (5000 in this case) of prior geomodel realizations. These realizations were constructed by first sampling high-level geological metaparameters from their prior distributions and then generating detailed realizations using geological modeling software (SGeMS) with the metaparameters as input. Coupled flow-geomechanical simulations were then performed for each model, with all nine projects operating simultaneously, over a 50-year time frame. The target injection rate for each project was 2.0~Mt~/year, though this was not achieved in many cases, especially at later time, because of the maximum BHP constraint.
 
DSI works directly with concatenated data streams, which include time-series of injection rates, surface displacements, BHPs, etc., all at multiple locations. DSI requires the use of a specialized data parameterization that is able to represent the various data types and their correlations accurately in terms of a reduced set of latent variables. This was achieved here by parameterizing the simulated responses and corresponding metaparameters jointly using a Wasserstein autoencoder. The resulting latent variables were then mapped to a Gaussian reference space using a RealNVP normalizing flow. DSI predictions over the 50-year time frame were then constructed, within a Bayesian framework, by conditioning to observations from the first 10~years of injection. A sequential Monte Carlo method was applied to provide posterior samples under two sets of observations. Set~1 consisted of injection rates, BHPs, and surface displacements, while Set~2 also included in-situ pressure measurements.

Before presenting DSI results, the high level of accuracy of the data parameterization, for both reconstruction and generation, was demonstrated. DSI was then applied to two synthetic cases. In both cases, the DSI posterior predictions generally tracked the true injection rates, BHPs, and surface displacements throughout the 50-year time frame. With Set~1 observations, the predicted project-average pressures closely followed the true pressure buildup, and the posterior ranges were much narrower than the prior. Although the use of Set~1 observations also reduced uncertainty in brine fluxes, the additional (in-situ pressure) data included in the Set~2 observations were shown to narrow the uncertainty range for these important quantities. We also achieved significant uncertainty reduction for some of the metaparameters, particularly the mean of log-permeability and Young’s modulus. Metrics other than brine flux may also be considered as a means for quantifying interproject interference. We demonstrated that our DSI framework is able to provide substantial uncertainty reduction for one such pressure-interference metric. 

There are many possible directions for future work in this area. With the current setup, the impact of more data, such as in-situ saturation or additional in-situ pressure measurements, could be quantified. A key advantage of DSI is that this type of assessment can be performed very quickly, without running additional high-fidelity simulations, once the prior ensemble has been simulated. The workflow could also be extended to treat more realistic models characterized by complex geology, irregular project boundaries, or variable injection schedules. The basin-scale model developed for the Broom Creek Formation in North Dakota represents one such example~\citep{yamamura2026basin}. It will also be useful to define and evaluate metrics to quantify pressure trespass and fair resource allocation, and to extend the DSI framework to predict these quantities. Once these extensions are achieved, our DSI framework could well be an important component in the management of multiple interacting storage projects.

\FloatBarrier

\section*{CRediT authorship contribution statement}
\textbf{Xiaowen He:} Conceptualization, Methodology, Software, Formal analysis, Visualization, Writing -- original draft.
\textbf{Louis J. Durlofsky:} Conceptualization, Methodology, Formal analysis, Supervision, Resources, Funding acquisition, Writing -- review \& editing.

\section*{Declaration of competing interest}
The authors declare that they have no known competing financial interests or personal relationships that could have appeared to influence the work reported in this paper. The second author is on the editorial board of this journal.

\section*{Acknowledgments}
We are grateful to the Stanford Center for Carbon Storage (SCCS) for financial support and to the SDSS Center for Computation for providing computing resources. We also thank Keisuke Yamamura for helpful discussions on basin-scale CO$_2$ storage modeling and Wenchao Teng for assistance with the SMC algorithm.

\putbib
\end{bibunit}

\clearpage

\begin{bibunit}
%\section*{Supplementary Material}

\setcounter{section}{0}
\setcounter{figure}{0}
\setcounter{table}{0}
\setcounter{equation}{0}

\renewcommand{\thesection}{S\arabic{section}}
\renewcommand{\thefigure}{S\arabic{figure}}
\renewcommand{\thetable}{S\arabic{table}}
\renewcommand{\theequation}{S\arabic{equation}}

\renewcommand{\theHsection}{S\arabic{section}}
\renewcommand{\theHfigure}{S\arabic{figure}}
\renewcommand{\theHtable}{S\arabic{table}}
\renewcommand{\theHequation}{S\arabic{equation}}

{\Titlefont\centering
Supplementary Material for ``Prediction of Basin-Scale
Flow Quantities in CCS from Pressure, Rate, and Surface
Displacement Data''\par}

\vspace{1em}

\section*{SM overview}
The following content is provided in Supplementary Material. In Section~S1 we describe the network architectures, loss functions, and training settings for the multimodal WAE and RealNVP flow used for data parameterization. Additional reconstruction and generation results using this data parameterization appear in Section~S2. Finally, additional DSI results for Case~2 are presented in Section~S3. 

\section*{S1.~WAE and RealNVP networks}
In Section~3.3 of the main text, we provide an overview of the WAE--RealNVP data parameterization. Detailed network configurations are listed in Table~\ref{tab:wae_flow_architecture}.

\begin{table}[htbp]
    \centering
    \small
    \renewcommand{\arraystretch}{1.25}
    \setlength{\tabcolsep}{4pt}
    \caption{
   Detailed configurations of the multimodal WAE and RealNVP flow. Here, $N_c=72$, $N_t=9$, $N_\theta=10$, and $N_\xi=64$.    }
    \label{tab:wae_flow_architecture}

    \begin{tabularx}{\textwidth}{@{}l l X c@{}}
        \toprule
        \textbf{Module}
        & \textbf{Operation}
        & \textbf{Parameters}
        & \textbf{Output size} \\
        \midrule

        \multirow{5}{*}{\shortstack[l]{Time-series\\encoder}}
        & Input & $\mathbf{x}$ & $N_t\times N_c$ \\
        & LSTM 1 & 96 hidden units & $N_t\times96$ \\
        & LSTM 2 & 96 hidden units & $N_t\times96$ \\
        & Flatten & -- & $96N_t$ \\
        & Linear & 96 units & $96$ \\
        \midrule

        \multirow{3}{*}{\shortstack[l]{Metaparameter\\encoder}}
        & Input & $\boldsymbol{\theta}$ & $N_\theta$ \\
        & Linear & 32 units & $32$ \\
        & Linear & 32 units & $32$ \\
        \midrule

        \multirow{2}{*}{Latent mapping}
        & Concatenation & -- & $128$ \\
        & Linear & $N_\xi$ units & $N_\xi$ \\
        \midrule

        \multirow{4}{*}{\shortstack[l]{Time-series\\decoder}}
        & Linear & 96 units & $96$ \\
        & Repeat & -- & $N_t\times96$ \\
        & LSTM & 96 hidden units & $N_t\times96$ \\
        & Linear & $N_c$ outputs at each time & $N_t\times N_c$ \\
        \midrule

        \multirow{2}{*}{\shortstack[l]{Metaparameter\\decoder}}
        & Linear & 32 units & $32$ \\
        & Linear & $N_\theta$ outputs & $N_\theta$ \\
        \midrule

        \multirow[c]{3}{*}{RealNVP}
        & Input & $\mathbf{z}$ & $N_\xi$ \\
        & Affine coupling $\times3$ & 2 hidden layers, 64 units each & $N_\xi$ \\
        & Output & $\boldsymbol{\xi}$ & $N_\xi$ \\
        \bottomrule
    \end{tabularx}
\end{table}

In Eq.~16 of the main text, we define the WAE loss function, which combines reconstruction errors with latent regularization. Specifically, the reconstruction and temporal increment terms for time-series data are defined as
\begin{align}
    \mathcal{L}_x &= \frac{1}{N_{\mathrm{train}}} \sum_{j=1}^{N_{\mathrm{train}}} \sum_{g=1}^{N_g} \omega_g \operatorname{MAE}\!\left(\widehat{\mathbf{x}}_g^{(j)}, \mathbf{x}_g^{(j)}\right), 
    \label{eq:wae_response_losses}
    \\
    \mathcal{L}_\Delta &= \frac{1}{N_{\mathrm{train}}} \sum_{j=1}^{N_{\mathrm{train}}} \sum_{g=1}^{N_g} \omega_g \operatorname{MAE}\!\left(\Delta\widehat{\mathbf{x}}_g^{(j)}, \Delta\mathbf{x}_g^{(j)}\right), 
    \label{eq:wae_increment_loss}
\end{align}
where $N_{\mathrm{train}}$ is the number of training realizations. The time series data has $N_g$ types (indexed by $g$), with each type assigned a specific weight $\omega_g$. For a given realization $j$ and time-series type $g$, the vectors $\mathbf{x}_g^{(j)}$ and $\widehat{\mathbf{x}}_g^{(j)}$ denote the target and reconstructed responses. We compute the mean absolute error (MAE) by averaging over all channels and time steps within each type of time-series data. To accurately capture dynamic trends, we also introduce a temporal increment operator $\Delta$. For any channel $c$ and time index $t$, this operator computes the difference between successive time points, $(\Delta\mathbf{x})_{t,c}=(\mathbf{x})_{t+1,c}
-(\mathbf{x})_{t,c}$. The quantity $\Delta\widehat{\mathbf{x}}$ is defined analogously. Thus, the loss term $\mathcal{L}_\Delta$ penalizes errors in the temporal increments. 

In this work, we consider six time-series types. These are injection rates, BHPs, surface displacements, monitoring pressures, average pressures, and brine fluxes. The group weights $\omega_g$ are set to 4, 4, 8, 5, 1, and 6, respectively, for these quantities. These weights were determined empirically, by comparing the reconstructed and simulated time series for each response type in preliminary WAE training runs, and then adjusting the weights accordingly.

The metaparameter reconstruction loss is evaluated as
\begin{equation}
    \mathcal{L}_\theta = \frac{1}{N_{\mathrm{train}}} \sum_{j=1}^{N_{\mathrm{train}}} \sum_{k=1}^{N_\theta} \left(\widehat{\theta}_k^{(j)}-\theta_k^{(j)}\right)^2,
    \label{eq:wae_meta_loss}
\end{equation}
where $k$ indexes the ${N_\theta}$ metaparameters. To calculate the maximum mean discrepancy (MMD) term, we compare the encoded training data $\mathbf{z}$ with independent samples $\mathbf{z}'$ from $P_0$ using an unbiased estimator of
squared MMD \citep{gretton2012kernel}. We use a multiscale Gaussian kernel,
\begin{equation}
    \kappa(\mathbf{z},\mathbf{z}') = \frac{1}{|\mathcal{S}|} \sum_{\sigma\in\mathcal{S}} \exp\!\left[-\frac{\|\mathbf{z}-\mathbf{z}'\|_2^2}{2\sigma^2}\right],
    \label{eq:wae_mmd_kernel}
\end{equation}
where $\mathcal{S}$ is a set of positive kernel bandwidths, $|\mathcal{S}|$ is total number of bandwidths used, and
$\|\cdot\|_2$ denotes the Euclidean norm. This multiscale formulation captures discrepancies across various latent length scales. In this study, $\mathcal{S}=\{2,4,8,16,32\}$.

We generate a total of 5000 realizations and divide them into 3500 training, 500 validation, and 1000 test samples. The WAE is trained for 600 epochs using the Adam optimizer with a batch size of 64 and an initial learning rate of $10^{-3}$. The learning rate is reduced by a factor of 0.8 after 10 epochs without improvement in the validation loss.

Although MMD regularization encourages the encoded distribution to align with $P_0$ (a standard Gaussian distribution in this work), it does not strictly enforce exact Gaussianity. Thus, we fix the trained WAE by applying a RealNVP normalizing flow to the latent vectors \citep{dinh2017density}. The RealNVP normalizing flow constructs an invertible map $T:\mathbb{R}^{N_\xi}\rightarrow\mathbb{R}^{N_\xi}$, which transforms the WAE latent coordinates to base coordinates, $\boldsymbol{\xi}=T(\mathbf{z})$, through a sequence of affine coupling layers. At each layer $\ell$, the input vector $\mathbf{u}$ is divided into two complementary partitions, $\mathbf{u}_1$ and $\mathbf{u}_2$, and mapped to the output vector $\mathbf{v}$ through
\begin{equation}
    \mathbf{v}_1=\mathbf{u}_1, \qquad \mathbf{v}_2=\mathbf{u}_2\odot\exp\!\left[s_\ell(\mathbf{u}_1)\right]+\tau_\ell(\mathbf{u}_1).
    \label{eq:flow_coupling}
\end{equation}
Here, $s_\ell$ and $\tau_\ell$ represent the log-scale and translation functions, and $\odot$ denotes elementwise multiplication. The standard Gaussian density on $\mathbb{R}^{N_\xi}$ is denoted by $\varphi_{N_\xi}$, and $\mathbf{J}_T(\mathbf{z})=\partial T(\mathbf{z})/\partial\mathbf{z}$ denotes the Jacobian of the flow. The change-of-variables formula gives the fitted density in WAE latent space as
\begin{equation}
    p_T(\mathbf{z})=\varphi_{N_\xi}\!\left[T(\mathbf{z})\right]\left|\det\mathbf{J}_T(\mathbf{z})\right|.
    \label{eq:SM_flow_density}
\end{equation}

We train this flow by minimizing the negative log-likelihood across all encoded training samples,
\begin{equation}
    \mathcal{L}_{\mathrm{flow}}=-\frac{1}{N_{\mathrm{train}}}\sum_{j=1}^{N_{\mathrm{train}}}\left\{\log\varphi_{N_\xi}\!\left[T(\mathbf{z}^{(j)})\right]+\log\left|\det\mathbf{J}_T(\mathbf{z}^{(j)})\right|\right\},
    \label{eq:SM_flow_training_loss}
\end{equation}
where $\mathbf{z}^{(j)}$ is the latent vector produced by the trained encoder for training realization $j$. 
When training the flow $T$, we keep the encoder parameters fixed at their learned values. For the RealNVP model, we train for 1000 epochs using the AdamW optimizer, with a batch size of 256, an initial learning rate of $3\times10^{-4}$, and a weight decay of $5\times10^{-4}$. The learning rate is reduced by a factor of 0.5 if the validation negative log-likelihood fails to improve for 15 epochs.

\section*{S2.~Additional data parameterization results}
\begin{figure}[htbp]
    \centering
    \includegraphics[width=\textwidth]{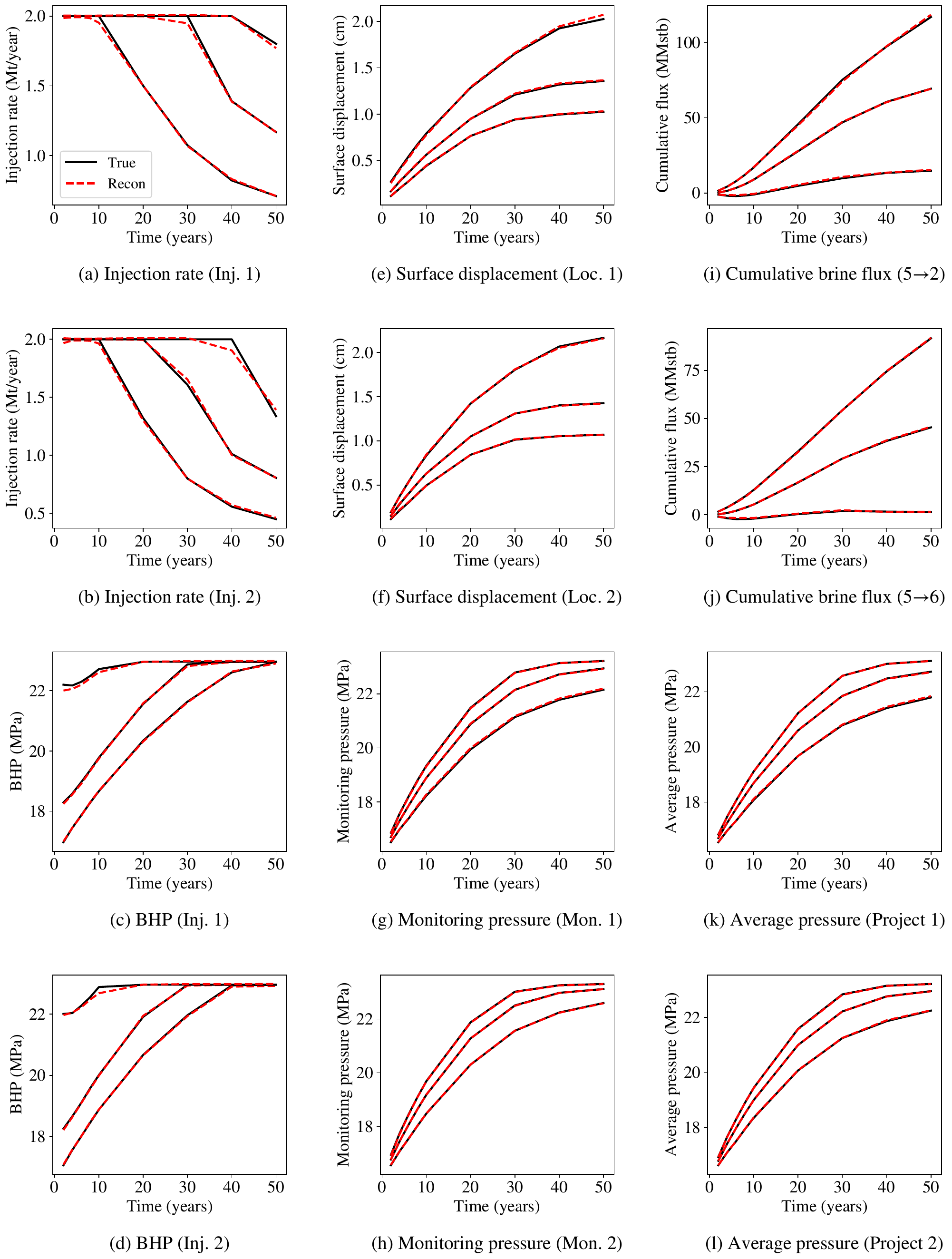}
    \caption{WAE reconstruction results for selected data variables in the test set: (a, b) injection rate at Injectors~1 and~2, (c, d) BHP at Injectors~1 and~2, (e, f) surface displacement at Locations~1 and~2, (g, h) monitoring pressure at Monitors~1 and~2, (i, j) cumulative brine flux from Project~5 to Projects~2 and~6, and (k, l) project-average pressure for Projects~1 and~2. Locations and numbering are shown in Fig.~4 of the main text. Solid black curves represent the $\mathrm{P}_{10}$, $\mathrm{P}_{50}$, and $\mathrm{P}_{90}$ percentiles of the simulation results from the test set, and dashed red curves denote the corresponding WAE reconstructions.}
    \label{fig:SM_reconstruction}
\end{figure}

\begin{figure}[htbp]
    \centering
    \includegraphics[width=\textwidth]{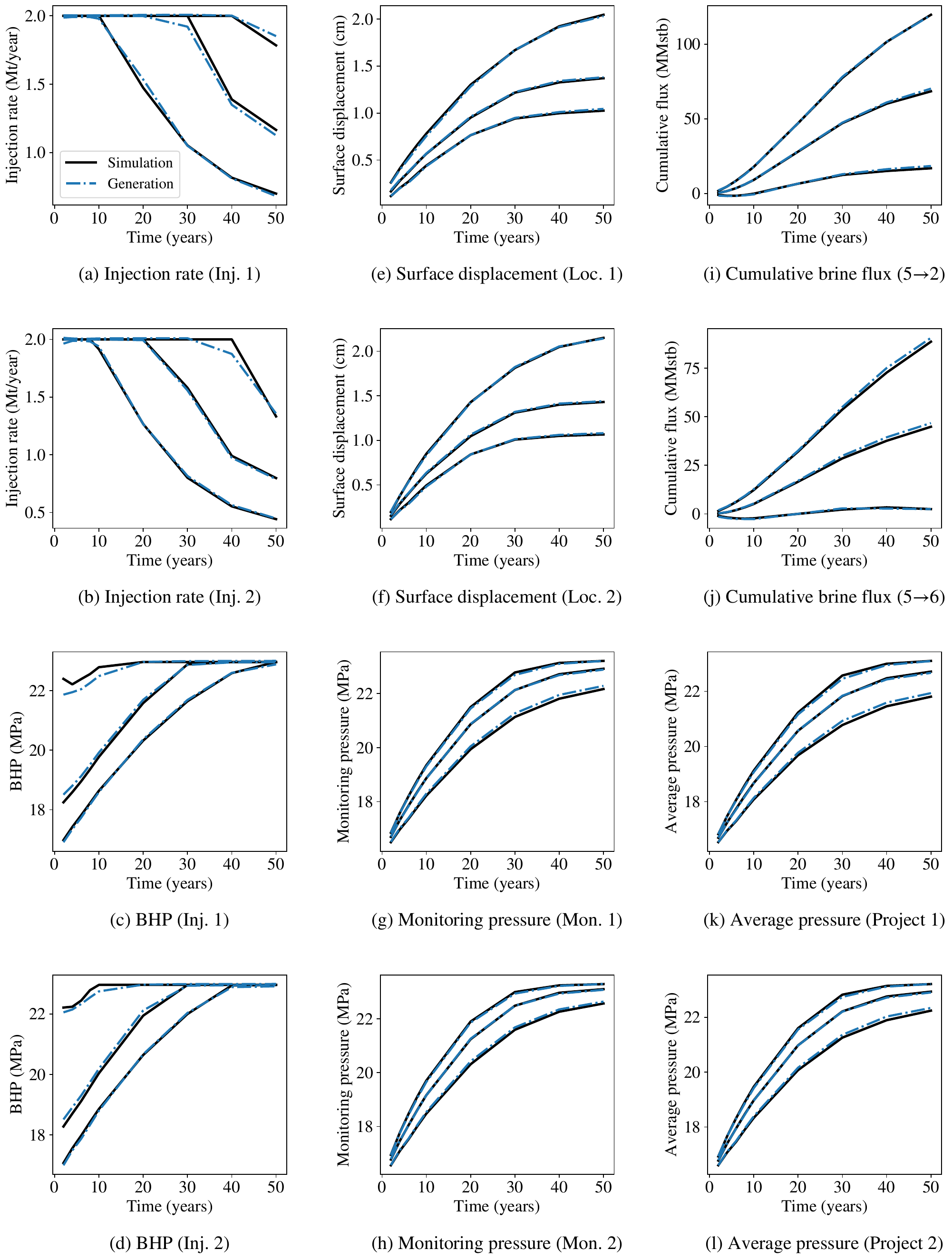}
    \caption{WAE--RealNVP generation results for selected data variables: (a, b) injection rate at Injectors~1 and~2, (c, d) BHP at Injectors~1 and~2, (e, f) surface displacement at Locations~1 and~2, (g, h) monitoring pressure at Monitors~1 and~2, (i, j) cumulative brine flux from Project~5 to Projects~2 and~6, and (k, l) project-average pressure for Projects~1 and~2. Solid black curves represent the $\mathrm{P}_{10}$, $\mathrm{P}_{50}$, and $\mathrm{P}_{90}$ percentiles of the simulation results from the test set, and dash-dotted blue curves denote the corresponding values for the generated responses.}
    \label{fig:SM_generation}
\end{figure}

To complement the data parameterization results in the main text, here we show injection rate and BHP for Injectors~1 and~2, surface displacement at Locations~1 and~2, and monitoring pressure at Monitors~1 and~2. We also consider cumulative brine flux from Project~5 to Projects~2 and~6, along with project-average pressure in Projects~1 and~2. For these quantities, both the WAE reconstructions (Fig.~\ref{fig:SM_reconstruction}) and the results generated by WAE--RealNVP (Fig.~\ref{fig:SM_generation}) closely reproduce the $\mathrm{P}_{10}$, $\mathrm{P}_{50}$, and $\mathrm{P}_{90}$ curves from the test set simulations.

\section*{S3.~Additional DSI results}
\begin{figure}[htbp]
    \centering
    \includegraphics[width=\textwidth]{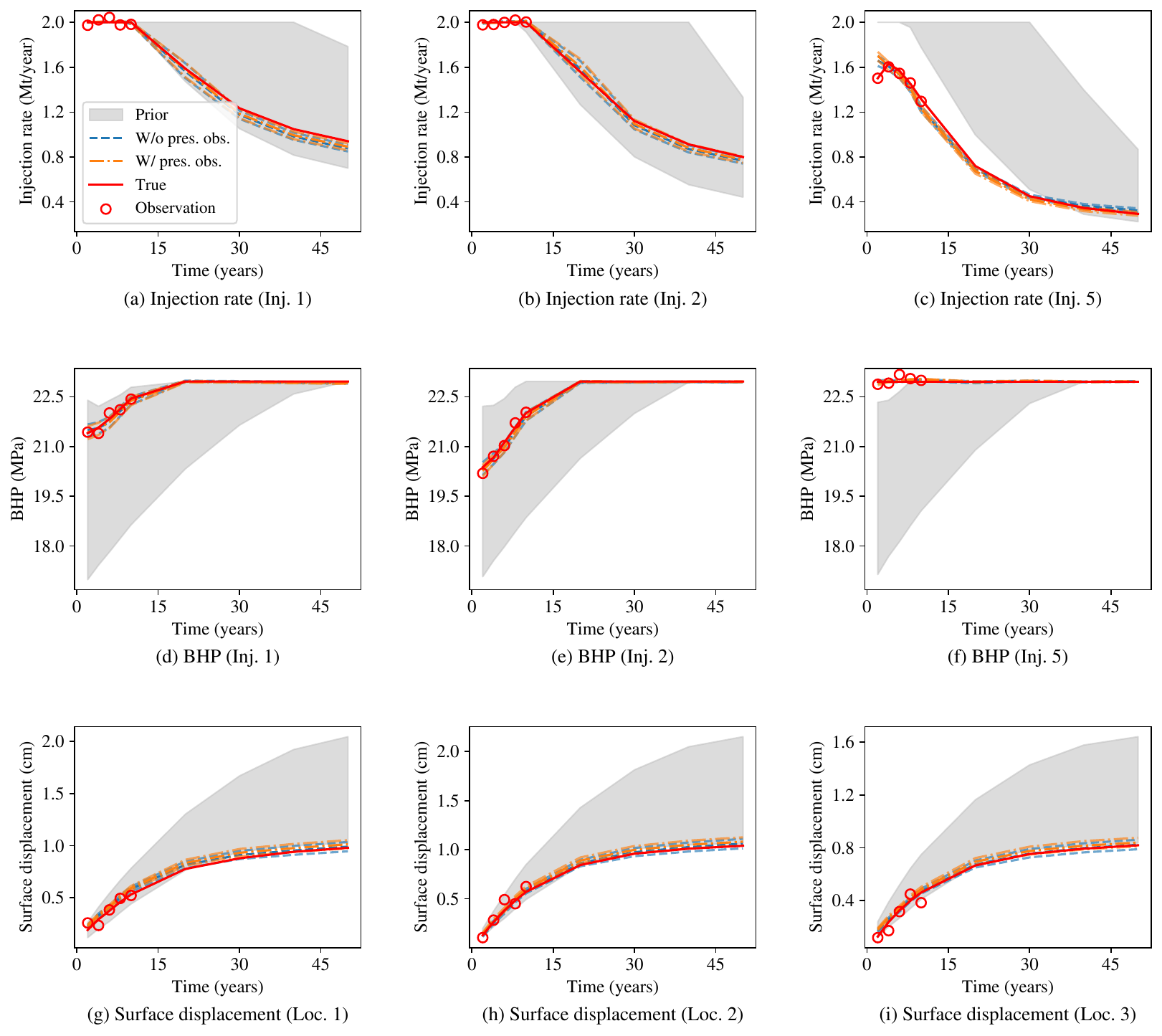}
    \caption{Prior and posterior predictions for Case~2: (a--c) injection rate and (d--f) BHP at Injectors~1, 2, and~5; and (g--i) surface displacement at Locations~1--3. Gray shaded regions indicate the prior $\mathrm{P}_{10}$--$\mathrm{P}_{90}$ ranges. Dashed blue and dash-dotted orange curves show the posterior $\mathrm{P}_{10}$, $\mathrm{P}_{50}$, and $\mathrm{P}_{90}$ predictions obtained without and with monitoring-pressure observations, respectively. Solid red curves denote the true responses, and open red circles represent the synthetic observations collected during the first 10~years.}
    \label{fig:posterior_wgir_bhp_disp_true2}
\end{figure}

The posterior predictions for injection rates, BHPs, and surface displacements for Case~2 are shown in Fig.~\ref{fig:posterior_wgir_bhp_disp_true2}. The accuracy is comparable to that observed in Case~1.
Compared to the prior, both sets of observations substantially reduce uncertainty across all three quantities, and the posterior predictions capture the main trends over both the history-matching and prediction periods. Note that the Injector~5 rates are well below the prior $\mathrm{P}_{10}$ response, and the surface displacements are all near their respective prior $\mathrm{P}_{10}$ responses. DSI is, however, able to provide accurate results for these quantities even though they are near the edge of the distribution.

\begin{figure}[htbp]
    \centering
    \includegraphics[width=\textwidth]{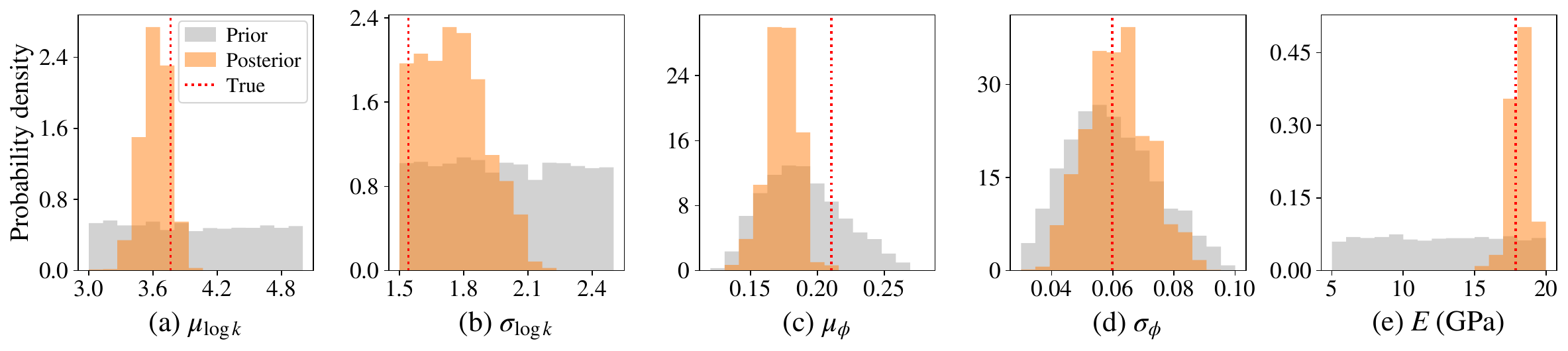}
    \caption{Prior and posterior marginal distributions of the metaparameters for Case~2: (a) mean log-permeability $\mu_{\log k}$, (b) standard deviation of log-permeability $\sigma_{\log k}$, (c) mean porosity $\mu_{\phi}$, (d) standard deviation of porosity $\sigma_{\phi}$, and (e) Young's modulus $E$. Gray and orange histograms represent the prior distributions and the posterior distributions (with monitoring-pressure observations), and dotted red vertical lines denote the true values.}
    \label{fig:posterior_metaparameters_true2}
\end{figure}

In Fig.~\ref{fig:posterior_metaparameters_true2} we show the prior and posterior marginal distributions for the five key metaparameters for Case~2 using Set~2 observations. The most significant uncertainty reduction is observed for $\mu_{\log k}$ and $E$.

\FloatBarrier
%\clearpage
% \bibliography{sn-bibliography}% 

\putbib
\end{bibunit}
\end{document}